\pdfoutput=1
\documentclass[twocolumn]{aastex701}

\usepackage{amsmath}

\shorttitle{GEODES II: Eccentricities of Gaia DR4 Companions}
\shortauthors{Bowler et al.}

\begin{document}

\title{Gaia Exoplanet Orbits, Demographics, and Evolution Survey (GEODES). II. \\ Nature, Nurture, and the Orbital Eccentricities of Super-Jupiters from DR4 Epoch Astrometry}

\author[0000-0003-2649-2288]{Brendan P. Bowler}
\affiliation{Department of Physics, University of California, Santa Barbara, Santa Barbara, CA 93106, USA}
\email{bpbowler@ucsb.edu}
\correspondingauthor{Brendan P. Bowler}

\author[0000-0003-0967-2893]{Erik A. Petigura}
\affiliation{Department of Physics \& Astronomy, University of California Los Angeles, Los Angeles, CA 90095, USA}
\email{petigura@astro.ucla.edu}

\author[0000-0003-4022-6234]{Marvin Morgan}
\affiliation{Department of Physics, University of California, Santa Barbara, Santa Barbara, CA 93106, USA}
\email{marv08@utexas.edu}

\author[0000-0002-4290-6826]{Judah Van Zandt}
\affiliation{Department of Physics, University of California, Santa Barbara, Santa Barbara, CA 93106, USA}
\email{judahvz@ucsb.edu}

\author[0000-0002-6618-1137]{Jerry W. Xuan}
\altaffiliation{51 Pegasi b Fellow}
\affiliation{Department of Earth, Planetary, and Space Science, 595 Charles E. Young Dr E, University of California, Los Angeles, CA 90095, USA}
\email{jxuan@ucsb.edu}

\author[0000-0003-3504-5316]{Benjamin Fulton}
\affiliation{NASA Exoplanet Science Institute/Caltech-IPAC, MC 314-6, 1200 E. California Blvd., Pasadena, CA 91125, USA}
\email{bjfulton@ipac.caltech.edu}

\author[0000-0003-2646-3727]{Lauren I. Biddle}
\affiliation{Department of Astrophysical Sciences, Princeton University, Princeton, NJ 08540, USA}
\email{lauren.biddle@princeton.edu}

\author[0009-0005-0100-7612]{Jack Foley}
\affiliation{Department of Physics \& Astronomy, University of California Los Angeles, Los Angeles, CA 90095, USA}
\email{jackfoley1929@g.ucla.edu}

\author[0000-0003-4557-414X]{Kyle Franson}
\altaffiliation{NHFP Sagan Fellow}
\affiliation{Department of Astronomy \& Astrophysics, University of California, Santa Cruz, CA 95064, USA}
\affiliation{Department of Astronomy, University of Michigan, Ann Arbor, MI 48109, USA}
\email{kfranson@utexas.edu}

\author[0000-0002-0531-1073]{Howard Isaacson}
\affiliation{Department of Astronomy, University of California Berkeley, Berkeley CA 94720, USA}
\email{hisaacson@berkeley.edu}

\author[0000-0003-2102-3159]{Rocio Kiman}
\affiliation{Department of Physics, University of California, Santa Barbara, Santa Barbara, CA 93106, USA}
\email{rociokiman@gmail.com}

\author[0000-0001-7961-3907]{Samuel W. Yee}
\altaffiliation{51 Pegasi b Fellow}
\affiliation{Department of Physics \& Astronomy, University of California Los Angeles, Los Angeles, CA 90095, USA}
\email{syee@astro.ucla.edu}

\author[0000-0002-2696-2406]{Jingwen Zhang}
\affiliation{Department of Physics, University of California, Santa Barbara, Santa Barbara, CA 93106, USA}
\email{jwzhang@ucsb.edu}

\begin{abstract}
The orbital eccentricities of substellar companions retain a record of their formation and dynamical evolution. Radial velocity surveys have shown that, on average, eccentricities rise from Jupiter-mass planets to brown dwarfs, but few companions spanning the broad transition region between these populations have well-measured orbits at a few au. We present orbit fits to the Gaia DR4 epoch astrometry of 614 giant planets, 592 brown dwarfs, and 575 low-mass stars (0.8--120~$M_\mathrm{Jup}$) orbiting G9--M1.5 dwarfs at $\approx$1--4~au in the DR4 gold sample. 
We infer their eccentricity distributions with hierarchical Bayesian modeling and a selection function that emulates the Gaia detection criteria and accounts for eccentricity biases. The mean eccentricity rises from $\mu_e \approx 0.3$ at 1~$M_\mathrm{Jup}$ to $\approx$0.5 at 10--20~$M_\mathrm{Jup}$, and to $\approx$0.6 near a mass ratio of 0.02. 
Companions between 9 and 20~$M_\mathrm{Jup}$ are more eccentric than those on either side of the brown dwarf desert, an excess more pronounced in mass ratio (4.5$\sigma$) than in mass (3.0$\sigma$).
Near 20~$M_\mathrm{Jup}$ and a mass ratio of 0.025, the eccentricity excess ends, the companion mass function drops into the brown dwarf desert, and host metallicity falls, which points to the upper end of disk-born companions.
Above this mass, brown dwarfs and low-mass stars have indistinguishable eccentricity distributions ($\mu_e \approx 0.47$). This fits a picture in which the eccentricities of companions below about 20~$M_\mathrm{Jup}$ reflect ``nurture''---the processes that excite them grow more effective with mass until the population of disk-born companions ends---whereas those of more massive companions reflect ``nature'' and are established during formation.
\end{abstract}


\section{Introduction}\label{sec:intro}

Orbital eccentricity is one of the few properties of a companion that preserves a record of its origin and past dynamics. Giant planets that form in a protoplanetary disk are expected to begin on nearly circular orbits, so their eccentricities must be raised afterward through planet--planet scattering \citep[e.g.,][]{Rasio1996, Chatterjee2008}, secular perturbations \citep[e.g.,][]{Naoz2016}, or interactions with the disk \citep[e.g.,][]{Goldreich2003}. Companions that form like binary stars, through the fragmentation of a collapsing core or a massive disk, are instead expected to inherit a broad range of eccentricities \citep{Offner2023}. The eccentricity distribution as a function of companion mass therefore offers a dynamical test of where planet-like formation ends and star-like formation begins, which need not coincide with the deuterium-burning limit near 13~$M_\mathrm{Jup}$. 
Indeed, several recent results point to a division between the two channels closer to 20~$M_\mathrm{Jup}$: the brown dwarf desert begins near a mass ratio of 0.02 \citep{VanZandtBowler2026, Thompson2026} and host metallicity drops near 23--25~$M_\mathrm{Jup}$ \citep{Giacalone2026,Segransan2026}.\footnote{Despite these emerging demographic differences, in this study we follow established convention by referring to companions below 13~$M_\mathrm{Jup}$ as giant planets, those between 13 and 80~$M_\mathrm{Jup}$ as brown dwarfs, and more massive companions as low-mass stars. }

Radial velocity (RV) surveys have long found that more massive giant planets tend to have more eccentric orbits; \citet{Ribas2007} showed that planets with minimum masses above about 4~$M_\mathrm{Jup}$ share the eccentricity distribution of binary stars, whereas less massive planets are less eccentric. Two recent hierarchical analyses of the California Legacy Survey have sharpened this picture. \citet{Gilbert2026} examined 70 companions between 0.8 and 80~$M_\mathrm{Jup}$ at 1--10~au and found that the mean eccentricity rises gradually, from $\approx$0.2 for Jupiter-mass planets (0.8--13~$M_\mathrm{Jup}$) to $\approx$0.5 for brown dwarfs (13--80~$M_\mathrm{Jup}$). \citet{Blunt2026} divided their sample near 3~$M_\mathrm{Jup}$; the less massive giant planets follow a distribution that declines from $e = 0$, whereas super-Jupiters of 3--20~$M_\mathrm{Jup}$ show a peak near $e \approx 0.3$. 

Other separation regimes tell a similar story. At 5--100~au, \citet{Bowler2020} found that imaged giant planets have lower eccentricities than brown dwarf companions, which display a broad distribution resembling that of stellar binaries. \citet{Roberts2026} recently refined this with VLTI/GRAVITY astrometry together with a larger compilation of 73 imaged companions and placed the division at $12 \pm 2$~$M_\mathrm{Jup}$, below which the eccentricity distribution peaks at $e = 0$. Closer in, warm Jupiters at 0.1--1~au span a broad range of eccentricities. They are more eccentric around metal-rich stars, a signature of planet--planet interactions \citep{Dawson2013, Morgan2025, Morgan2026}, and at higher planet masses \citep{Dong2026}. Transiting brown dwarfs now number more than 50, but whether their eccentricities resemble those of giant planets or of stellar binaries remains debated, in part because tides have circularized the closest orbits \citep{Vowell2025, Gan2025, Subjak2026, Ferreira2026}. However, each of these samples contains at most a few dozen companions above several Jupiter masses, and at a few au the brown dwarf desert \citep{Grether2006} limits how many more can be found.

Gaia DR4 \citep{Gaia2016, GaiaDR4, Fabricius2026} enlarged this sample by more than an order of magnitude. The DR4 astrometric exoplanet pipeline searched about 5.8 million sources and produced about 150,000 orbital solutions \citep{Sahlmann2026}, complementing the orbits of the binary-star pipeline \citep{Arenou2026}. From these, \citet{Sozzetti2026} compiled a catalog of about 8200 astrometric exoplanet candidates, and \citet{Segransan2026} defined a ``gold sample'' of 1800 companions below 120~$M_\mathrm{Jup}$ with validated orbits, 566 of which are below 13~$M_\mathrm{Jup}$. However, catalog eccentricities cannot be used directly for population studies. Individual eccentricities are poorly constrained at low signal-to-noise ratios, maximum-likelihood estimates are biased \citep{Hogg2010}, and the detectability of a companion itself depends on its eccentricity. 

This study is part of the Gaia Exoplanet Orbits, Demographics, and Evolution Survey (GEODES), a collaboration to identify, validate, and characterize the most promising Gaia hosts of planetary and substellar companions \citep{VanZandt2026}. The first GEODES study examined three accelerating systems ahead of DR4; here we turn to the population of DR4 orbits. We present orbit fits to the DR4 epoch astrometry of the gold sample and a small extension of it, together with a selection function built from injection-recovery tests that emulate the DR4 detection criteria for each object. We infer population-level eccentricity distributions with hierarchical Bayesian modeling. Section~\ref{sec:data} describes the sample, the orbit fits, and how well they recover eccentricities, Section~\ref{sec:popmodel} the population model and selection function, and Section~\ref{sec:tests} the validation tests and our correction at low S/N. Results are presented in Section~\ref{sec:results} and discussed in Section~\ref{sec:discussion}.

\section{Data and Orbit Fits}\label{sec:data}

\subsection{Sample and Epoch Astrometry}\label{sec:sample}

Our starting point is the gold sample of \citet{Segransan2026}, which is drawn from the single-Keplerian (K1A0) solutions in the DR4 validation table for alternative orbital models. The gold sample requires a ``strict'' solution; a host with a spectral type between G9 and M1.5; a dark companion (\texttt{p\_dark} $\geq 0.9$ and \texttt{c\_bright} $< 0.1$); a companion mass $m_{2,\mathrm{dark}} \leq 120$~$M_\mathrm{Jup}$; the \texttt{metallicity\_conditionned} flag; no white dwarf companion candidate; an orbital period of 300--3000~d; and a parallax of at least 5~mas. A strict solution passes the following three cuts: 
a Bayesian information criterion improvement of $\Delta\mathrm{BIC} \geq 5$ over the best model without an orbit, 
a periodogram false-alarm probability (FAP) of at most $10^{-2}$, and a semimajor axis at least twice its uncertainty ($a_0/\sigma_{a_0} \geq 2$).
Here $a_0$ is the angular semimajor axis of the photocenter orbit, the small ellipse that the system's center of light traces on the sky as the host and companion orbit their common center of mass, and $\sigma_{a_0}$ is its uncertainty in the orbital solution from the Gaia Data Processing and Analysis Consortium (DPAC). For a dark companion the photocenter follows the host star, so $a_0$ is the size of the host's reflex orbit, about 0.1~mas for the giant planets in our sample.

We also include the 151 solutions that satisfy every gold criterion except $a_0/\sigma_{a_0} \geq 2$, because this cut preferentially removes eccentric orbits and is not part of our model of the selection function (Section~\ref{sec:selection}).
After applying the period, parallax, and mass cuts to our own refit values (Section~\ref{sec:fits}), 104 remain, for an extended sample of 1904 companions. 
These added companions are indeed eccentric: the 38 with S/N $\geq 13$ have a mean eccentricity of 0.61 in our fits, compared with 0.47 for the gold-sample companions with S/N $\geq 13$.

\begin{figure}[t]
\centering
\includegraphics[width=\columnwidth]{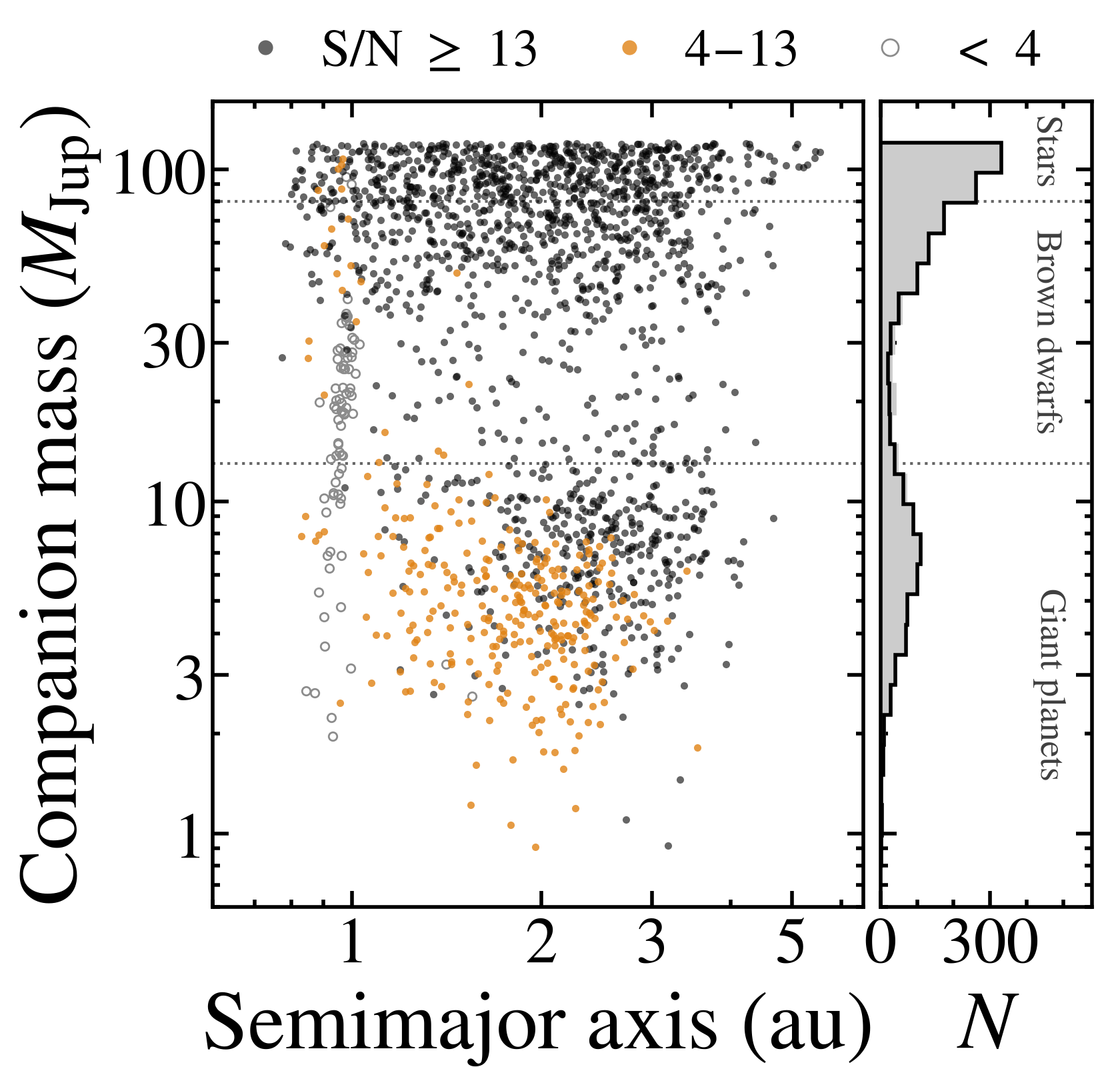}
\caption{Companion mass versus semimajor axis for the 1862 companions in this sample spanning 0.8--120~$M_\mathrm{Jup}$. Black circles have S/N $= a_0/\sigma_\varpi \geq 13$ (Section~\ref{sec:fits}) and orange circles have S/N of 4--13, which together form the adopted sample of 1781 giant planets, brown dwarfs, and stars.  Open circles have S/N $< 4$ and are not included in this analysis.  Masses originate from our orbit fits, and semimajor axes from the refit periods and total masses. Dotted lines mark 13 and 80~$M_\mathrm{Jup}$. The right panel shows the mass distribution of all companions (gray) and of the adopted sample (black outline). The band of open circles near 0.96~au consists of orbits with periods near 1~yr, where $\sigma_\varpi$ is inflated (Section~\ref{sec:fits}).}
\label{fig:sample}
\end{figure}

Epoch astrometry for the 1800 gold-sample sources and the 151 added solutions is retrieved from the DR4 bulk repository.
The along-scan measurements from the astrometric-field CCDs that entered the astrometric solution are combined into one measurement per field-of-view transit, with uncertainties equal to the formal errors scaled by the scatter within each transit (a median inflation of 1.1). The hosts have a median $G$ magnitude of 12.0 and a median of 78 transits over the $\approx$5.3~yr DR4 baseline. 
Between the 5th and 95th percentiles, host masses span 0.61--0.98~$M_\odot$ and companions orbit at 0.9--3.8~au (Figure~\ref{fig:sample}).

\subsection{Orbit Fits}\label{sec:fits}

We fit each source with a custom orbit-fitting pipeline, independent of DPAC, using a single-star astrometric model plus a Keplerian photocenter orbit.
The model has 15 parameters: the five astrometric parameters, a pseudocolor term, the four Thiele--Innes constants, the period $P$, the eccentricity $e$, the periastron phase $\phi$, a jitter term added in quadrature to the per-transit uncertainties, and the scale $s$ of the prior on the Thiele--Innes constants.
The phase sets the time of periastron through the mean anomaly, $M(t) = 2\pi t/P - \phi$, with $t$ measured from J2017.5.
Following \citet{Hernandez2026}, we fit a free jitter instead of adopting the excess noise from the single-star solution.
The priors are uniform in $\ln P$ within a factor of 2.5 of the catalog period, in $e$ below 0.98, in $\phi$, and in the logarithms of the jitter and $s$.
The astrometric parameters have flat priors, the pseudocolor term has a zero-mean Gaussian prior, and the Thiele--Innes constants have a zero-mean Gaussian prior of width $s$, which together with the uniform prior on $\ln s$ amounts to an approximately log-uniform prior on the orbit size\footnote{This prior also slightly favors edge-on orbits, but it does not bias the eccentricities: the injected companions of Section~\ref{sec:validation} have isotropic orientations and were fit with the same prior, and they recover the injected mean eccentricity at every S/N bin, including values where most of the planets reside.}.
A flat prior on the Thiele--Innes constants would instead weight the orbit size by $a_0^3$; with such a prior, posteriors at low signal-to-noise ratio pile up at $e > 0.9$ with inflated $a_0$.
The astrometric parameters, pseudocolor term, and Thiele--Innes constants enter the model linearly, so at each trial value of the other five parameters we analytically marginalize over them rather than sampling them.
We sample the other five as $\ln P$, $\sqrt{e}\cos\phi$, $\sqrt{e}\sin\phi$, and the logarithms of the jitter and $s$.

\begin{figure*}[t]
\centering
\includegraphics[width=\textwidth]{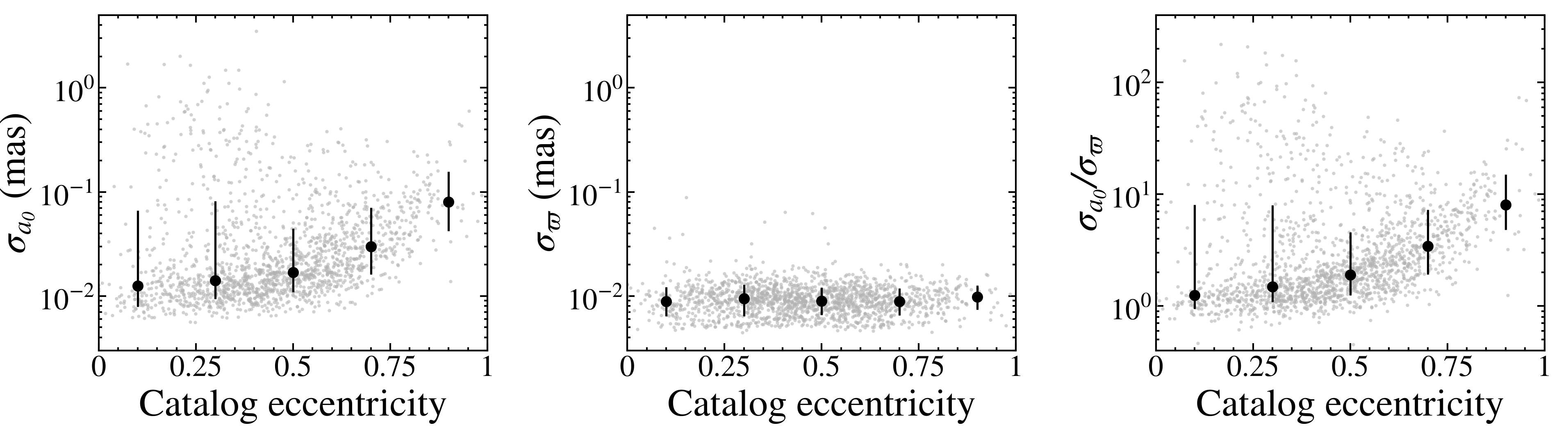}
\caption{DPAC uncertainties versus catalog eccentricity for the 1673 gold-sample solutions with periods above 400~d. Left: semimajor-axis uncertainty. Middle: parallax uncertainty, on the same scale. Right: ratio of the two. Gray points show individual solutions, and black circles show medians in bins of 0.2 in eccentricity with their 16th--84th percentile ranges. At a given $a_0$, the DPAC significance $a_0/\sigma_{a_0}$ falls steeply with eccentricity, whereas $\sigma_\varpi$ does not depend on it, so we adopt $a_0/\sigma_\varpi$ as the S/N.}
\label{fig:siga0}
\end{figure*}

Posteriors are sampled with \texttt{emcee} \citep{ForemanMackey2013} using a mixture of differential-evolution and stretch moves. For each source we run four independent ensembles of 40 walkers, each started from its own draws from the likelihood on a coarse grid of period, eccentricity, and periastron phase, for 3000 steps, and discard the first third as burn-in. We consider a fit converged when, for each sampled parameter and for $e$, the rank-normalized split $\hat{R}$ across the four ensembles \citep{Vehtari2021} is below 1.01, every ensemble spans at least 50 integrated autocorrelation times, and the bulk and tail effective sample sizes exceed 400. Fits that fail are extended and the tests are repeated on the last two thirds of each chain. All 1904 fits pass, 99.4\% of them within 11,000 steps; the slowest are high-S/N brown dwarfs and low-mass stars. In the final chains the largest $\hat{R}$ of any parameter is 1.002 and the smallest effective sample size is about 8400. We retain 3000 samples for each source, drawn from the pooled ensembles.

Our fits agree with the catalog orbits. For the 1800 gold sources the median ratios of refit to catalog period and $a_0$ values are 1.001 and 1.000, and the median eccentricity difference is $-0.001$ with an rms of 0.10. Companion masses are computed from the refit $a_0$, period, and parallax with the catalog host mass (\texttt{m1\_g\_rp\_eem}), assuming a dark companion, and then placed on the DPAC mass scale using the ratio of catalog to recomputed mass for each object (median 1.054). For the mass ratios and semimajor axes we adopt the corresponding DPAC host masses (\texttt{m1} in the DR4 \texttt{nss\_masses} table), which come from isochrone fits to each star's luminosity \citep[Section~11.9 of][]{ArenouDoc2026} and are 8\% higher than the color-based masses.

We adopt $a_0/\sigma_\varpi$ as the signal-to-noise ratio (S/N) of each orbit.  The DPAC processing instead measures the significance of an orbit as $a_0/\sigma_{a_0}$ \citep{Halbwachs2023}, and the third strict cut (Section~\ref{sec:sample}) is a threshold on this quantity. We do not use it as the S/N because $\sigma_{a_0}$ grows with eccentricity, whereas $\sigma_\varpi$ does not: in the gold sample at $P > 400$~d, the median ratio $\sigma_{a_0}/\sigma_\varpi$ rises from 1.3 for $e < 0.2$ to 8 above 0.8 (Figure~\ref{fig:siga0}). Binning or selecting in $a_0/\sigma_{a_0}$ would therefore also sort the orbits by eccentricity. 
The parallax uncertainty depends mainly on the brightness of the star and on the number and geometry of its observations, which makes $a_0/\sigma_\varpi$ closely related to the signal-to-noise ratio of the astrometric signature per field crossing, $\alpha/\sigma_\mathrm{fov}$, used to forecast Gaia's planet yield \citep{Perryman2014}. For a dark companion $a_0 = \alpha$, and averaged over the sky for the nominal mission, $\sigma_\varpi \approx 0.31\,\sigma_\mathrm{fov}$ \citep{Perryman2014}, so $a_0/\sigma_\varpi \approx 3\,\alpha/\sigma_\mathrm{fov}$.

\begin{figure*}[p]
\centering
\includegraphics[width=0.73\textwidth]{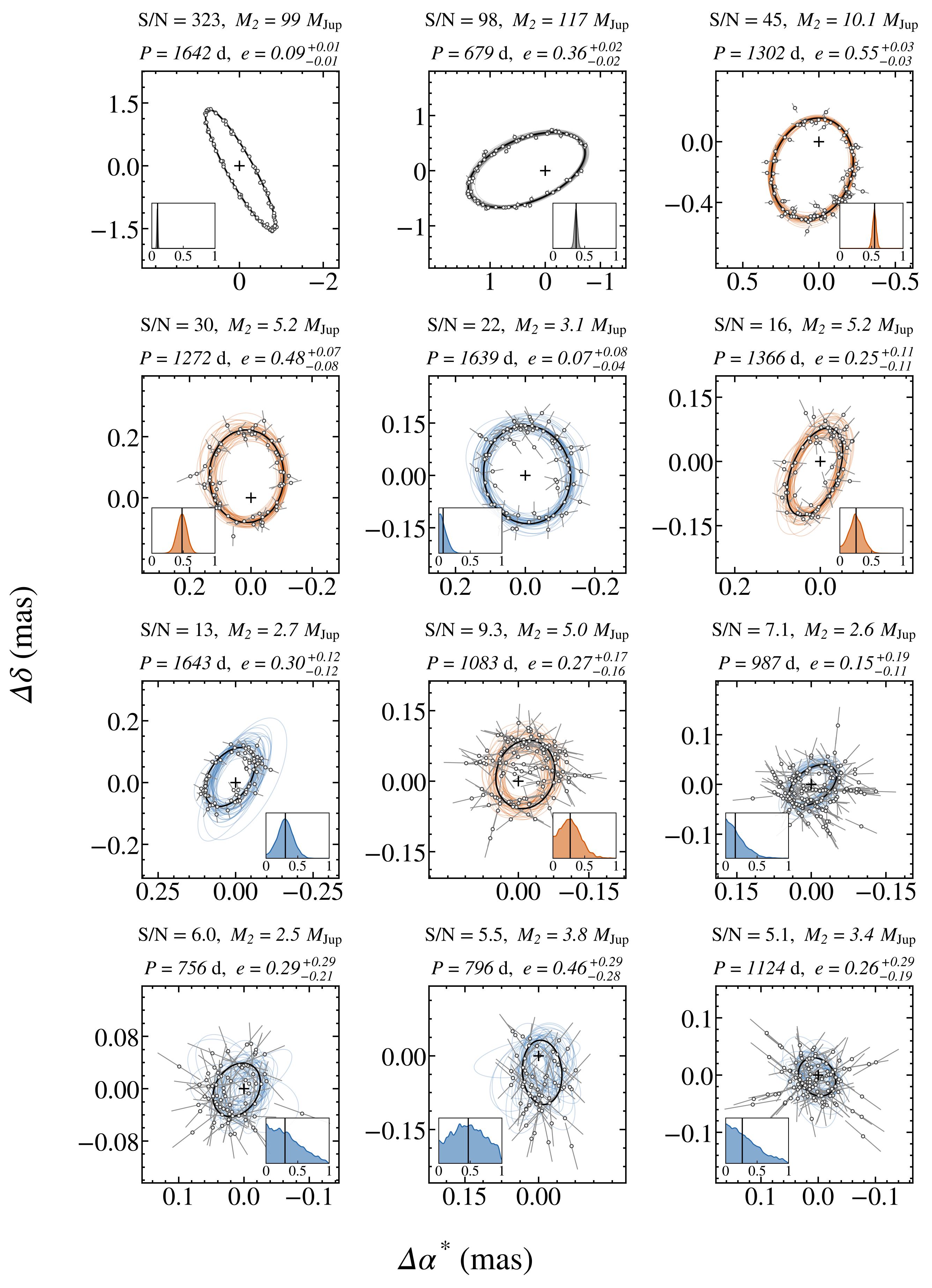}
\caption{Orbit fits to Gaia DR4 epoch astrometry across the range of S/N in our sample. Each panel shows the photocenter orbit of one system on the sky, with east to the left and panels ordered by decreasing S/N: 40 posterior draws (colored lines), the maximum a posteriori orbit (black), and the per-transit along-scan measurements (open circles), each placed at the model position offset by its along-scan residual and shown with its 1$\sigma$ uncertainty along the scan direction. The single-star part of the model has been removed, and the plus sign marks the barycenter. Insets show the eccentricity posterior, with a vertical line at the median. From left to right and top to bottom, the panels show Gaia DR4 2089715100920212608, 5560192682049104512, 4571943831342222464, 2156708619276524416, 4601226918366107520, 5880991756547263488, 5905749150634025856, 4893718623629214592, 1834221175976179712, 2299433994592524544, 4362193434086530816, and 1825214560853313024. Colors distinguish giant planets below 4~$M_\mathrm{Jup}$ (blue), planets between 4 and 13~$M_\mathrm{Jup}$ (orange), and low-mass stars (gray). }
\label{fig:gallery}
\end{figure*}

Figure~\ref{fig:sample} shows the masses and semimajor axes of the companions. Of the 1904 objects, 1862 have refit masses of 0.8--120~$M_\mathrm{Jup}$; 40 of the remaining 42 move above 120~$M_\mathrm{Jup}$ after refitting. The 1781 of these with S/N $\geq 4$ form our adopted sample (Section~\ref{sec:snrcal}). The sample includes 639 companions below 13~$M_\mathrm{Jup}$, 646 between 13 and 80~$M_\mathrm{Jup}$, and 577 above 80~$M_\mathrm{Jup}$. Brown dwarfs and low-mass stars are present because \citet{Segransan2026} built the gold sample to trace the brown dwarf desert across the substellar boundary, and the desert appears here as a dearth of companions at $\approx$15--35~$M_\mathrm{Jup}$. 
Low-mass stars near the hydrogen-burning limit are much fainter in the Gaia $G$ band than the K and early M dwarfs they orbit. A 120~$M_\mathrm{Jup}$ companion to a K4 dwarf of 0.77~$M_\odot$, the median host mass of our sample, is about 7~mag fainter in $G$, or about 1/700 as bright as its host \citep{Pecaut2013}, so it shrinks the photocentric orbit by only about 1\%. These companions therefore pass the dark-companion criteria, and for our purposes they form a large reference population with high S/N.
The vertical band of low-S/N objects near 0.96~au consists of orbits with periods of 340--400~d. Near a period of 1~yr the orbit is partly degenerate with the parallactic motion, which inflates $\sigma_\varpi$ and lowers our S/N. These orbits make up 69 of the 78 companions above 13~$M_\mathrm{Jup}$ with S/N $< 13$. Most fall below S/N of 4 and outside our adopted sample, and excluding them changes the results at S/N $\geq 13$ by less than 0.01.

Figure~\ref{fig:gallery} shows the fits for 12 systems that span the range of S/N in our sample, from 320 to about 5. At the highest S/N the per-transit measurements lie on the orbit, and eccentricities are measured to $\pm$0.01. By S/N of 13--30 the measurements scatter visibly about the orbit and eccentricity uncertainties grow to about 0.1, and below S/N of about 6 the posteriors span most of the range from 0 to 1. Individually, these companions constrain $e$ only weakly, so any population analysis must use their full posteriors (Section~\ref{sec:eccmeasure}).

\subsection{How Well Gaia Measures Eccentricity}\label{sec:eccmeasure}

Most of the giant planets in our sample are detected at modest S/N: almost half have S/N $< 13$ and nearly 90\% have S/N $< 30$, so their individual eccentricities are uncertain by about 0.1 or more. To measure how often Gaia detects such orbits and how well it recovers their eccentricities, we inject 72,215 companions into the epoch data of 393 single stars that match the gold hosts in brightness, number of transits, and scanning pattern (Section~\ref{sec:validation}), so that every injection includes real Gaia noise. The injections span S/N of 3--600 and eccentricities of 0--0.98, which we divide into cells 0.1~dex wide in S/N and 0.1 wide in $e$; we add injections until each of the 230 cells holds at least 50 (a median of 200), with up to about 1750 at the lowest S/N, where few are recovered. For each injection we choose the S/N and compute the angular semimajor axis of the photocenter orbit as $a_0 = (\mathrm{S/N})\,\sigma_\varpi$, where $\sigma_\varpi$ is the parallax uncertainty of the star's single-star solution. Periods are sampled on a log-uniform grid between 300 and 3000~d, and orientations are isotropic. Every injection is passed through the emulated detection criteria (Section~\ref{sec:selection}), and 8686 of the 28,507 recovered injections, a median of 30 per cell, are refit with the same orbit model and priors as the real sample (Section~\ref{sec:fits}), using one ensemble of 40 walkers run for 3000 steps. The first 9825 injections also form the end-to-end test of Section~\ref{sec:validation}. Each cell is weighted equally below, so the results do not depend on how the injections are distributed.

\begin{figure*}[p]
\centering
\includegraphics[width=0.85\textwidth]{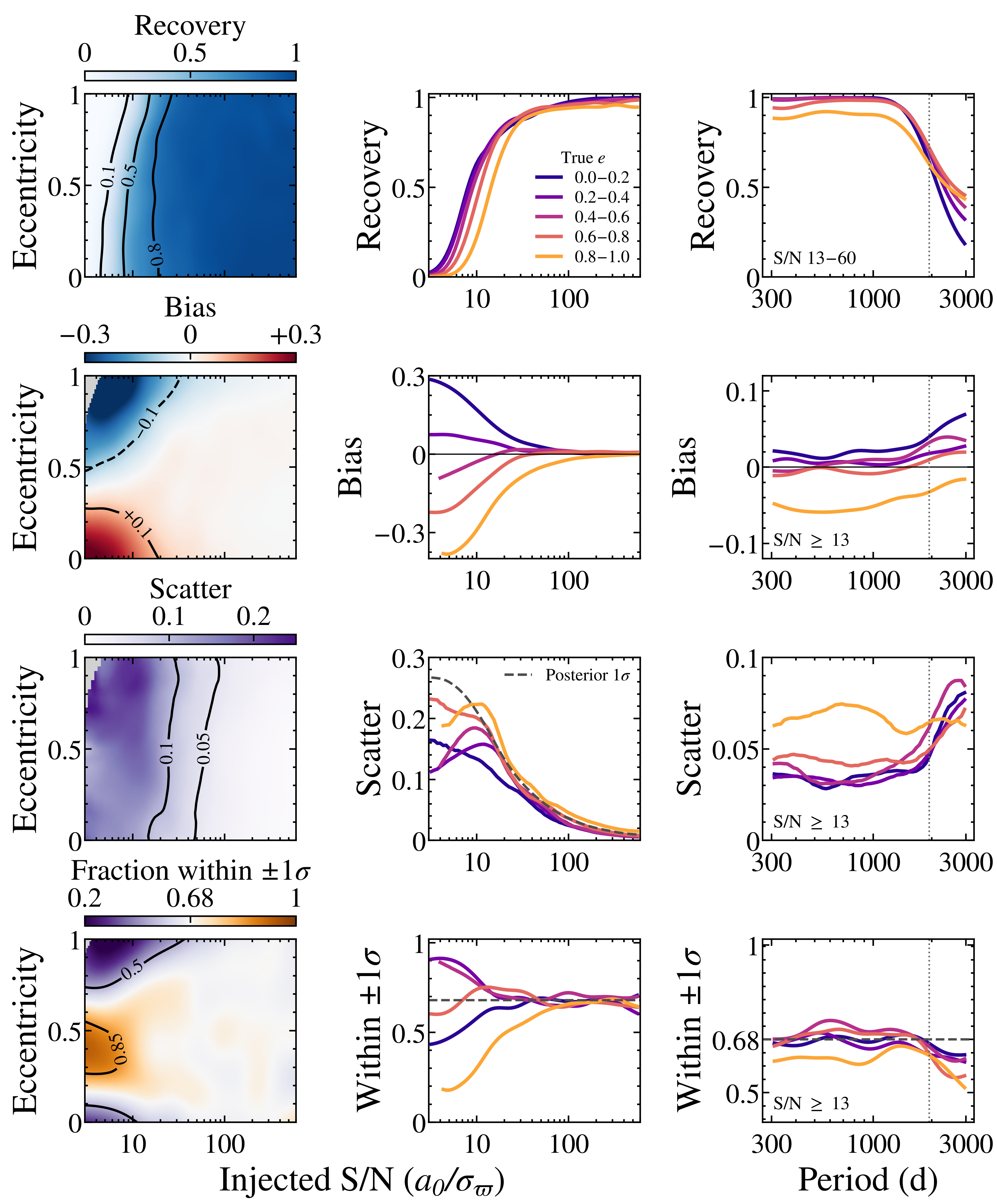}
\caption{Detection and measurement of eccentricity for 72,215 companions injected into the epoch astrometry of 393 single stars (Section~\ref{sec:eccmeasure}). Rows show, from top to bottom, the recovery, the fraction of injections that pass the detection criteria; the bias, the average of the posterior median minus the true eccentricity; the scatter, half the 16th--84th percentile range of that difference, which is the typical error in a single eccentricity; and the fraction within $\pm1\sigma$, the fraction of recovered injections whose true eccentricity lies inside their 68\% credible interval, which tests whether the quoted uncertainties are the right size. Left: maps of injected S/N and true eccentricity. Middle: the same quantities as a function of S/N for five ranges of true eccentricity. The dashed line in the scatter panel shows the posterior $1\sigma$, half the width of the 68\% credible interval, and dashed lines in the bottom row mark 0.68. Right: the same quantities as a function of period.  The dotted line marks the 5.3~yr DR4 baseline. Below S/N of about 15, eccentric orbits are harder to detect and posterior medians are pulled toward the middle of the range, whereas above S/N of about 50 eccentricities and their uncertainties are accurate.}
\label{fig:eccgrid}
\end{figure*}

We summarize results of these injection experiments with four quantities, each evaluated at a given true S/N and eccentricity (Figure~\ref{fig:eccgrid}).
The \emph{recovery} is the fraction of injections that pass the detection criteria. The next two describe the errors in the measured eccentricities of recovered injections. The \emph{bias} is the average difference between the posterior median eccentricity and the true value, and the \emph{scatter} is the spread of that difference (half its 16th--84th percentile range, or 1$\sigma$ for a Gaussian).  For example, a scatter of 0.05 means that a single eccentricity is typically off by about 0.05. The scatter can be compared with the posterior $1\sigma$, half the width of the 68\% credible interval, which is the uncertainty that a single fit reports. The last quantity tests these reported uncertainties rather than the eccentricities themselves. The \emph{fraction within $\pm1\sigma$} is the fraction of recovered injections whose true eccentricity lies inside the 68\% credible interval. A value of 0.68 means that the quoted uncertainties are the right size, whereas higher or lower values mean that they are too large or too small.

Above S/N of about 50, eccentricities are measured accurately: nearly every orbit is recovered, the bias is a few hundredths at most, the scatter matches the posterior $1\sigma$, and the fraction within $\pm1\sigma$ is close to 0.68. Below S/N of about 15, two things change: eccentric orbits become harder to detect, and posterior medians are pulled toward the middle of the range. At S/N of 10, about 60\% of orbits with $e < 0.2$ are recovered, compared with only 20\% of those with $e > 0.8$, and at S/N of 5 the medians overestimate the eccentricities of near-circular orbits by about 0.25 and underestimate those of highly eccentric ones by about 0.4. Recovery also falls for periods beyond about 1200~d, to about 70\% at the 5.3~yr baseline for S/N of 13--60, because the proper motion absorbs part of a long orbit, although the bias there remains small.

The pull toward the middle and the shape of the scatter curves have a common origin. As the S/N falls, each posterior relaxes toward the uniform prior of the fits, and the median of a broad posterior confined between $e = 0$ and 1 lies near the middle of that range whatever the true value. This explains why the scatter stops growing below S/N of about 10 and turns over for moderate eccentricities: the medians increasingly reflect the prior rather than the noise, so they vary less from one injection to the next. The posterior $1\sigma$ likewise levels off near 0.26, close to the value of 0.34 for a flat posterior. These broad intervals nearly always contain a true eccentricity of 0.2--0.6 but often miss one near 0 or 1, so at low S/N the fraction within $\pm1\sigma$ is too high for moderate eccentricities and too low for extreme ones. Averaged over a uniform spread of eccentricities, which matches the prior, it stays at 0.63--0.68 at every S/N, as expected for posteriors dominated by their prior.

The bias, scatter, and quoted uncertainties of individual eccentricities, on the other hand, do not need to be corrected in our framework. The hierarchical model we use takes advantage of the full posterior shape of each companion (Section~\ref{sec:hbm}), so a broad posterior adds little information rather than pulling the population mean toward the middle.  

These results help shape how we analyze the sample of Gaia planets. Two effects change which companions enter the catalog, and we correct for both. First, detection depends on eccentricity, in a way that changes with S/N and period. The detection probability $p_i(e)$ of each companion, computed from injections at its period and $a_0$ into its own epochs, models this directly (Section~\ref{sec:selection}). Second, at S/N $< 13$ the real catalog contains fewer eccentric orbits than these injections predict, for reasons we have not identified (Section~\ref{sec:validation}). We correct for this empirically, with a factor calibrated on an independent sample of M-dwarf binaries (Section~\ref{sec:snrcal}).

\section{Population Model}\label{sec:popmodel}

\subsection{Hierarchical Model}\label{sec:hbm}

We model the eccentricities in a given subset as draws from a Beta distribution,
\begin{equation}
f(e) = \frac{\Gamma(\alpha+\beta)}{\Gamma(\alpha)\,\Gamma(\beta)}\, e^{\alpha-1}(1-e)^{\beta-1},
\label{eq:beta}
\end{equation}

\noindent whose shape parameters $\alpha$ and $\beta$ together set the location and width of the distribution. However, rather than $\alpha$ and $\beta$, we use the mean $\mu_e$ and concentration $\kappa_e$ \citep{Ferrari2004,Dong2023},
\begin{equation}
\mu_e = \frac{\alpha}{\alpha+\beta}, \qquad \kappa_e = \alpha+\beta, \qquad \sigma_e^2 = \frac{\mu_e(1-\mu_e)}{\kappa_e+1},
\label{eq:mukappa}
\end{equation}

\noindent so that $\alpha = \mu_e\kappa_e$ and $\beta = (1-\mu_e)\kappa_e$, and $\sigma_e$ is the standard deviation. The mean is the quantity we report and model, and our data constrain it far better than the width, so $\alpha$ and $\beta$ are strongly correlated along lines of constant mean whereas $\mu_e$ and $\kappa_e$ are nearly independent. 
Separating the mean from the concentration also makes trends simple to model: the mean can change with mass, mass ratio, or S/N, while the groups being compared share a single concentration $\kappa_e$ (Section~\ref{sec:tests} and Appendix~\ref{sec:breakmodels}).

Following \citet{Hogg2010}, the posterior samples of each object $i$ are binned into a normalized histogram with bins of width 0.005 in $e$, and $H_{ik}$ is its value in bin $k$. Because the orbit fits adopt a uniform prior on $e$, these histograms act directly as likelihoods. The selection-corrected likelihood of the population parameters is
\begin{equation}
\mathcal{L}(\mu_e, \kappa_e) = \prod_i \frac{\sum_k H_{ik}\, f_k(\mu_e, \kappa_e)}{\sum_k p_i(e_k)\, f_k(\mu_e, \kappa_e)},
\label{eq:like}
\end{equation}

\noindent where $f_k$ is the probability of the Beta distribution in bin $k$, $e_k$ is the center of that bin, and $p_i(e)$ is the probability that a companion with the period and $a_0$ of object $i$ would be detected at eccentricity $e$. We evaluate $\mathcal{L}$ on a grid of 321 values of $\mu_e$ between 0.05 and 0.85 and 28 logarithmically spaced values of $\kappa_e$ between 1.5 and 150, with equal weight on every grid point, 
which corresponds to a prior uniform in $\mu_e$ and in $\ln\kappa_e$, or $p(\alpha, \beta) \propto (\alpha+\beta)^{-2}$.
We report the median and 68\% credible interval of $\mu_e$ marginalized over $\kappa_e$. 
\footnote{We do not adopt the truncated Gaussian hyperpriors on $\alpha$ and $\beta$ recommended by \citet{Nagpal2023} for small samples of imaged companions. These favor broad distributions, and a broad Beta distribution with a low mean has a long tail toward high eccentricities. With a large enough sample the data override this preference, but in the sparsest bins the prior raises $\mu_e$ (for example, from 0.27 to 0.35 for the eight companions between 0.8--1.6~$M_\mathrm{Jup}$). }

\subsection{Selection Function}\label{sec:selection}

Our goal is to infer the eccentricity distribution of the companion population rather than of the catalog, and the two differ because the detection criteria themselves depend on eccentricity.
We compute the detection probability $p_i(e)$ in Equation~\ref{eq:like} from injection-recovery tests on each object's own epoch data.
These differ from the injections of Section~\ref{sec:eccmeasure}, which map how recovery and eccentricity errors depend on S/N and eccentricity in general; here the detection probability is computed separately for each companion, at its own period, $a_0$, epochs, and scan angles.
Synthetic orbits with the fitted period and $a_0$, an isotropic orientation, a random periastron time, and $e = 0$, 0.3, 0.5, 0.7, 0.85, and 0.95 are evaluated at the epochs and scan angles of the object's transits, and each transit is assigned independent Gaussian noise with a standard deviation equal to its uncertainty and the fitted jitter added in quadrature, with 14 realizations at each eccentricity. At each eccentricity we estimate $p_i$ as $(k + 0.5)/(n + 1)$ for $k$ detections in $n = 14$ trials and interpolate linearly in $e$. 
We use Gaussian noise because the selection function must be evaluated at each host's own epochs and scan angles, and a host's real measurement noise cannot be separated from the signal of the companion it already hosts. Injections into the real epoch data of single stars with matched scanning patterns test this assumption directly (Section~\ref{sec:validation}), and they are detected at the same rates as their Gaussian-noise twins.

An injection is detected if it passes three emulated criteria. 
The first is $\Delta\mathrm{BIC} \geq 5$, computed on a grid of period, eccentricity, and periastron time, where at each grid point the five astrometric parameters, the pseudocolor term, and the four Thiele--Innes constants are fitted by weighted linear least squares and the jitter is optimized.
The second is a FAP of at most $10^{-2}$, where we approximate $\log_{10}\mathrm{FAP} = q + 6.2$ with $q = [(N-10)/2]\,\log_{10}(\chi^2_\mathrm{circ}/\chi^2_0)$; here $N$ is the number of transits, $\chi^2_0$ is that of the single-star model, and $\chi^2_\mathrm{circ}$ is that of the best circular orbit at the highest periodogram peak. The third mirrors the DPAC period search, which scans circular orbits between 1 and 50,000~d \citep{Sahlmann2026}: the highest peak of that periodogram must lie within one frequency resolution element of the true period, $|1/P_\mathrm{peak} - 1/P| < 1/T$, where $T$ is the time span of the data. For real DR4 solutions, our emulated $\Delta\mathrm{BIC}$ is 1.1--1.25 times the catalog value with no strong dependence on eccentricity, and raising our threshold to 6 to compensate has no effect on the results. The emulated FAP has a rank correlation of 0.97 with the catalog values.

At S/N $< 13$ the detection probability, averaged over all companions, falls from about 0.7 for circular orbits to about 0.3 at $e = 0.9$, and the selection term in Equation~(\ref{eq:like}) alone raises the mean eccentricity by up to 0.08 in the mass bins of Table~\ref{tab:results}, before the empirical correction of Section~\ref{sec:snrcal}.
At S/N $\geq 13$ the detection probability depends less on eccentricity, and not monotonically.
Companions above 23~$M_\mathrm{Jup}$ are detected with a probability of 0.91--0.95 at every eccentricity, so the correction changes their means by less than 0.01. For giant planets below 6.5~$M_\mathrm{Jup}$, moderately eccentric orbits are detected more often than circular ones (0.74--0.76 at $e = 0.5$ in the 1.6--3.2 and 3.2--6.5~$M_\mathrm{Jup}$ bins, compared with 0.67--0.69 at $e = 0$), and only orbits with $e \gtrsim 0.8$ are disfavored. This probably reflects their long periods, which are comparable to or longer than the 5.3~yr baseline: a periastron passage within the data produces a larger signal than circular motion, part of which the proper-motion terms absorb. For these planets the correction therefore lowers the mean. Table~\ref{tab:results} lists the means at S/N $\geq 13$ with and without the selection term. The correction lowers them by 0.01 and 0.02 at 1.6--3.2 and 3.2--6.5~$M_\mathrm{Jup}$ and by 0.05 for all companions below 4~$M_\mathrm{Jup}$ combined, so a little under half of the difference between that group and more massive companions at S/N $\geq 13$ comes from the selection model. The three companions between 0.8--1.6~$M_\mathrm{Jup}$ at S/N $\geq 13$ are an extreme case: none of the circular orbits injected into their data was detected, and their corrected mean depends almost entirely on the selection model. Section~\ref{sec:validation} tests the correction with injected companions.

\section{Validation}\label{sec:tests}

\subsection{Injected Companions}\label{sec:validation}

\begin{figure*}[t]
\centering
\includegraphics[width=\textwidth]{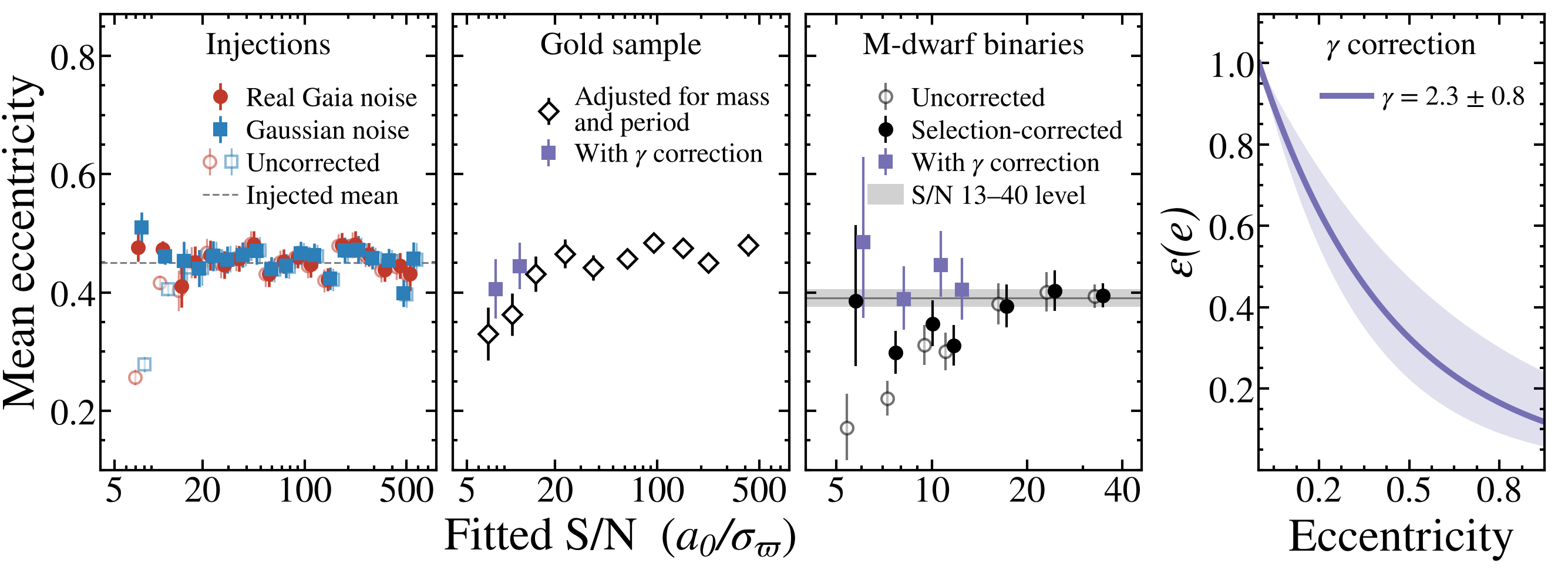}
\caption{Tests of the full procedure and of the low-S/N correction. First panel: selection-corrected mean eccentricity versus fitted S/N for companions injected into the epoch data of 393 single stars (red circles) and into Gaussian noise (blue squares). Open symbols omit the selection term, and the dashed line marks the injected mean of 0.45. Second panel: the gold sample from the joint model of Section~\ref{sec:validation}, without (open diamonds) and with (purple squares) the $\gamma$ correction at S/N $< 13$. Third panel: the M-dwarf binaries used to calibrate $\gamma$ (Section~\ref{sec:snrcal}), without the selection term (open circles), with it (filled circles), and with the correction (purple squares).  The gray band shows the 68\% range of the selection-corrected mean for all of these binaries at S/N of 13--40, the level that the correction is calibrated to recover at S/N $< 13$.   Fourth panel: the factor $\epsilon(e) = \exp(-\gamma e)$ that the correction applies to the detection probability, for $\gamma = 2.3 \pm 0.8$ (median and 68\% range). The injections recover the input at every S/N, whereas the gold sample and the M-dwarf binaries fall low at S/N $< 13$ until the correction is applied.}
\label{fig:injection}
\end{figure*}

We test the procedure in two ways, which answer different questions.
First, to check the population model itself, we fit it to 480 simulated systems with Gaussian noise and no selection; it recovered a mean of 0.423 for a true mean of 0.431.
Second, to check the Gaussian noise assumed by the selection functions of Section~\ref{sec:selection}, we injected companions into the epoch data of 393 single stars. These are not the gold hosts themselves but other stars near them on the sky: the DR4 epoch astrometry is distributed in files ordered by sky position, and we took the single stars from the same blocks of these files as 80 randomly selected gold hosts, so they share the hosts' scanning patterns. They match the hosts in $G$ (within 0.3~mag) and number of transits, have unit-weight errors below 1.4, show no significant acceleration, and have no entry in any DR4 non-single-star table. Twenty-five companions were injected into each star, 9825 in all, with $e$ drawn from a Beta distribution with $\mu_e = 0.45$ and $\kappa_e = 4.2$ and $P$ log-uniform between 300 and 3000~d. 
For each star, $a_0/\sigma_\varpi$ was drawn log-uniformly between 3 and 80 for 4 of the 25 companions, between 3 and 13 for 18 of them, which sample the low-S/N regime densely, and between 80 and 600 for the remaining 3, which extend the test to the highest S/N of the gold sample. The 18 low-S/N companions of each star enter only the bins below a fitted S/N of 13, so that each bin samples a smooth distribution of injected S/N.
The injections were passed through the same detection criteria, orbit fits, period cut, selection functions, and population model as the real sample.

For an input mean of 0.45, the recovered mean is 0.41--0.48 in every S/N bin (Figure~\ref{fig:injection}). Gaussian-noise twins of every injection, with the same orbits, epochs, and scan angles, pass our detection criteria at the same rates (60\%, 26\%, and 98\% for the three sets) and give posterior median eccentricities within 0.02 of the real-noise values on average, so real noise has no measurable effect.

The real sample behaves differently. 
In a joint model that fits a separate mean for each S/N bin while allowing for differences with companion mass and orbital period, the mean eccentricity is 0.47 above S/N 40 but $0.33 \pm 0.04$ and $0.36 \pm 0.04$ at S/N of 4--9 and 9--13, respectively, below the real-noise injections in the same bins by $0.14 \pm 0.05$ and $0.11 \pm 0.04$ (Figure~\ref{fig:injection}). This deficit appears at every companion mass (Table~\ref{tab:results}) and is absent from the injections. We examined several possible causes. 
DPAC also fits each source with models that add an acceleration or a second orbit, and sources better described by those models are removed from the single-orbit sample; this affects 7\%--13\% of solutions, independent of S/N and eccentricity.
Scan-angle systematics do not change the trend. Our emulated FAP disagrees with the catalog values in an eccentricity-dependent way, but in the opposite sense: the emulator is harsher on eccentric orbits than DPAC, which would make our correction too strong, not too weak. Among companions between 40 and 120~$M_\mathrm{Jup}$ at S/N $\geq 40$, eccentricity shows no dependence on host mass, distance, or period (all within $\pm$0.02), so no obvious physical variable connects eccentricity with S/N. A step in the DPAC processing that we do not emulate, such as the convergence of the nonlinear orbit fit from a circular starting solution, remains possible. 
Alternatively, this deficit may be related to our choice of a Beta distribution for the population model. A model that is not flexible enough to follow the true shape of the population can compensate by shifting its mean, which could manifest as a deficit of high-eccentricity orbits and would be strongest at the lowest S/N levels.
Regardless, above S/N of 13 the real sample lies within 0.04 of its high-S/N value. Rather than discard the companions below this threshold, we calibrate the deficit empirically in Section~\ref{sec:snrcal}.

\subsection{An Empirical Correction at Low S/N}\label{sec:snrcal}

\begin{figure*}[t]
\centering
\includegraphics[width=\textwidth]{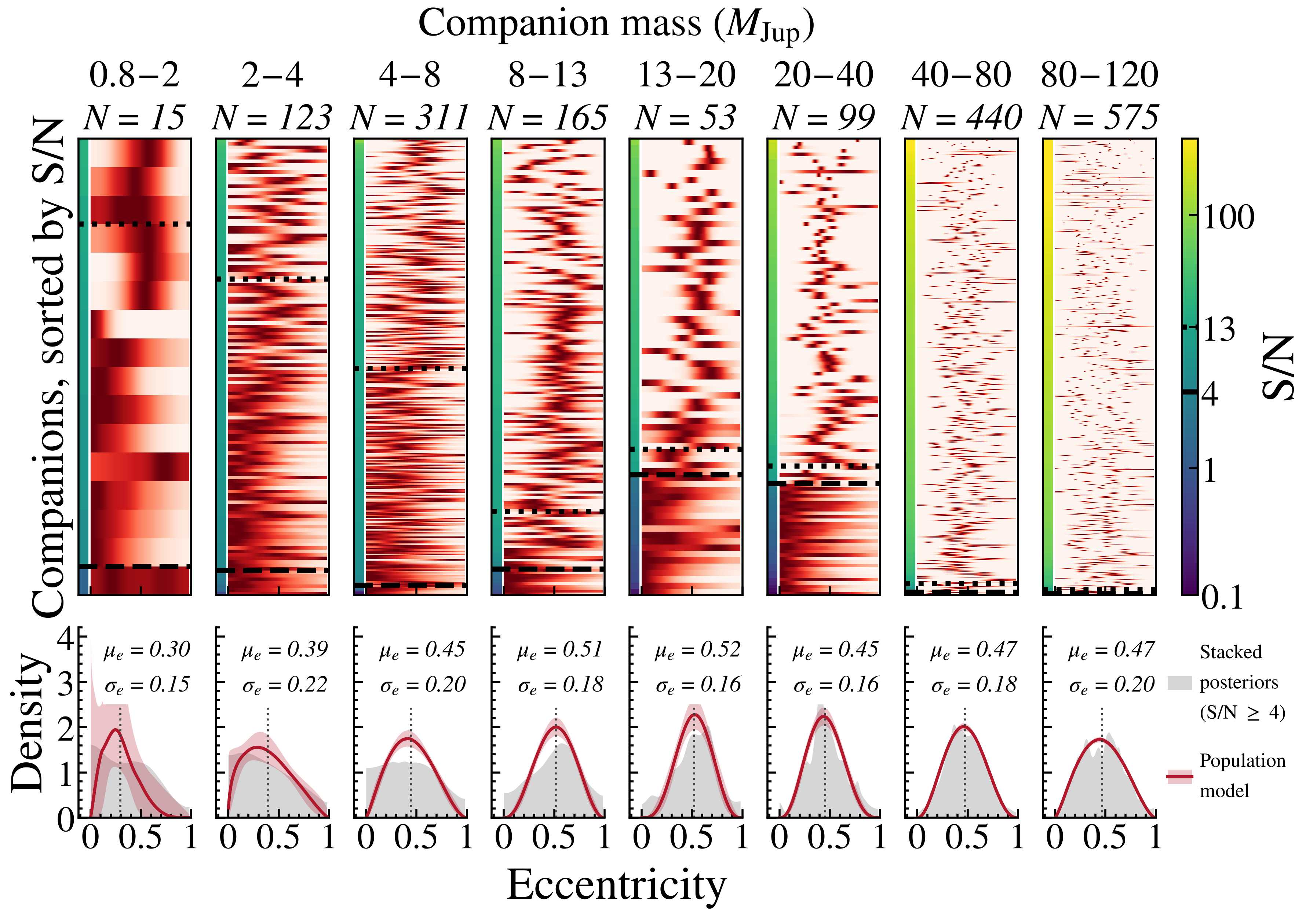}
\caption{Individual eccentricity posterior and population distributions in eight bins of companion mass. Top: each row shows the posterior probability distribution of one companion. Rows are ordered by S/N, which the strip at the left of each panel shows on the color scale at right. All 1862 companions between 0.8 and 120~$M_\mathrm{Jup}$ appear; the 81 below the dashed line at S/N $= 4$ are excluded from the adopted sample, and the number of adopted companions is given above each panel. The dotted line marks S/N $= 13$, below which the empirical correction of Section~\ref{sec:snrcal} applies. Bottom: selection-corrected population distribution of the adopted companions (red line and band: median and 68\% range), with its mean $\mu_e$ (dotted line) and standard deviation $\sigma_e$. Gray regions show the stacked posteriors of the same companions, without any selection correction and smoothed by 0.015 in $e$ for display. Giant planets are mostly measured near the detection limit and have broad posteriors, whereas the eccentricities of brown dwarfs and stars above 40~$M_\mathrm{Jup}$ are typically measured to a few hundredths.}
\label{fig:towers}
\end{figure*}

\begin{figure*}[t]
\centering
\includegraphics[width=0.9\textwidth]{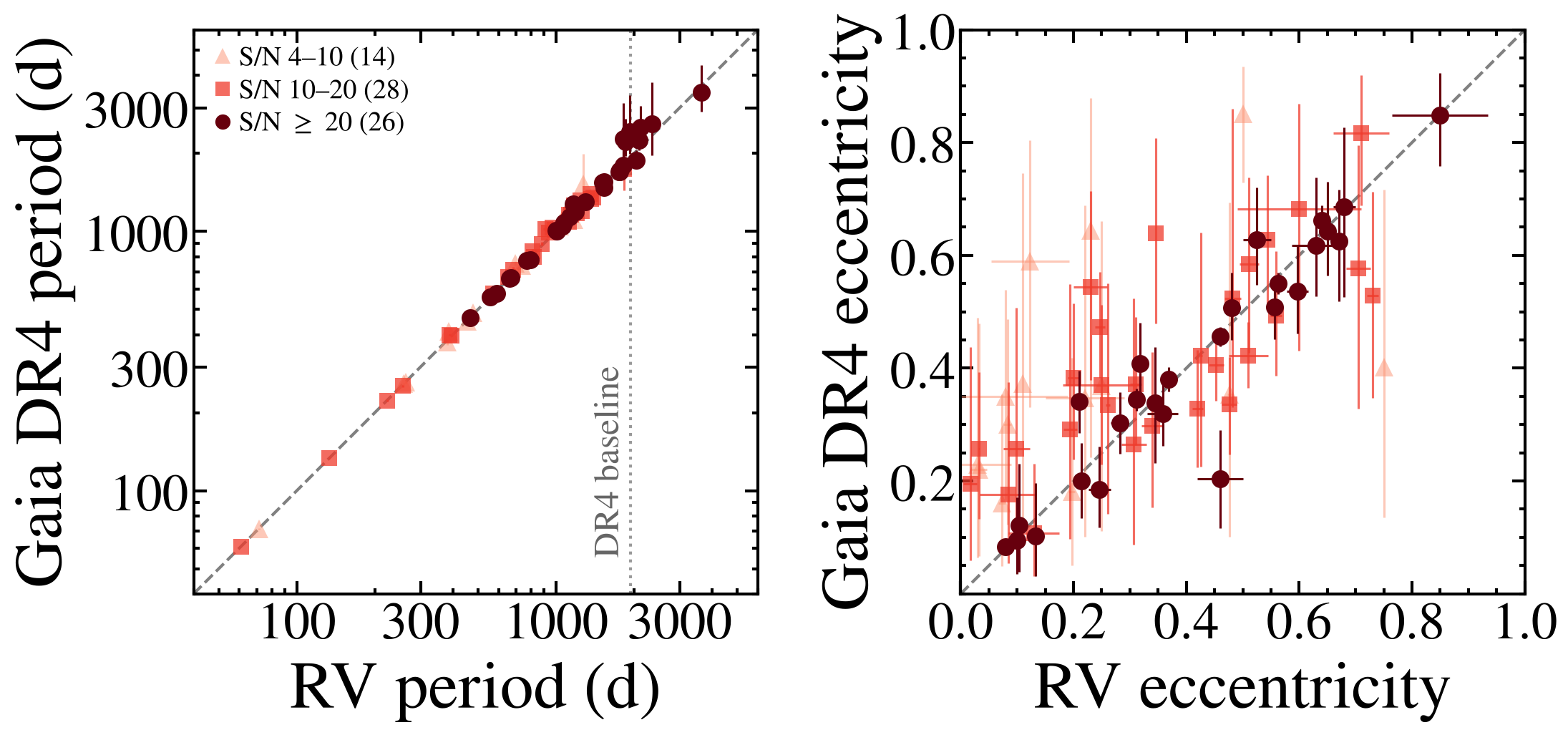}
\caption{Orbit fits to the DR4 epoch astrometry of known RV companions. Left: posterior median period from our fits versus the RV period for the 73 companions with S/N $\geq 4$. Five fits yield periods more than 15\% longer than the RV period, four of them near the 5.3~yr DR4 baseline (dotted line). Right: posterior median eccentricity versus RV eccentricity for the 68 companions whose periods agree, with 68\% credible intervals. In both panels, symbols mark S/N of 4--10 (light triangles), 10--20 (squares), and $\geq 20$ (dark circles).  At S/N $\geq 20$ our eccentricities agree well with the RV values.}
\label{fig:knownrv}
\end{figure*}

Because injections do not reproduce the deficit, we calibrate it on companions whose eccentricity distribution is already known from higher S/N. The calibration sample consists of K1A0 solutions outside the gold sample with companion masses of 40--120~$M_\mathrm{Jup}$, periods of 450--1900~d, and M1.5--M5.5 hosts, which are too late in spectral type for the gold sample. It is defined in the same way as the science sample (Section~\ref{sec:sample}): it includes the solutions that pass the other two strict cuts but fail $a_0/\sigma_{a_0} \geq 2$, with the period and mass cuts applied to our refit values for these, and every companion is placed in an S/N bin using our refit $a_0$. We refit and injection-tested them exactly as for the gold sample, which gives 401 calibration companions at S/N of 4--13 (53 of them failing only the $a_0/\sigma_{a_0}$ cut), 201 at S/N of 13--40, and 291 at S/N of 40--100. 
Because we refit only part of the strict solutions above S/N of 9, each added solution is weighted by the fraction of strict solutions refit at the same S/N. With the selection model of Section~\ref{sec:popmodel}, the mean eccentricity is 0.42 (0.41--0.44) at S/N of 40--100 and 0.39 (0.38--0.41) at 13--40, but 0.32 (0.30--0.35) at 9--13 and 0.33 (0.28--0.38) at 4--9. These companions therefore show the same deficit as the gold sample.

We model this deficit as an additional selection step that our injections do not capture, a factor $\epsilon(e) = \exp(-\gamma e)$ in the detection probability of orbits with S/N $< 13$.
The detection tests emulated by the injections act on the measured astrometry, so $p_i$ appears only in the denominator of Equation~(\ref{eq:like}). The cause of the additional loss is unknown, so we treat it as a function of the true eccentricity, and $\epsilon(e)$ multiplies both $H_{ik}$ and $p_i(e_k)$. Its normalization then cancels for each object, and a positive $\gamma$ means that eccentric orbits are lost more often than the injections predict. Fitting all calibration companions at S/N of 4--13 together with those at S/N of 13--40, which share one Beta distribution, gives $\gamma = 2.3 \pm 0.8$; separate fits give $2.2 \pm 0.9$ at S/N of 9--13 and $2.8 \pm 1.2$ at 4--9, so we adopt a single value. For $\gamma \approx 2.3$, an orbit with $e = 0.5$ is retained about a third as often, relative to a circular one, as the injections predict, and an orbit with $e = 0.8$ about a sixth as often. We find no dependence on S/N or period within this range: $\gamma = 1.7 \pm 1.3$ and $2.6 \pm 1.2$ at S/N of 9--11 and 11--13, and $2.2 \pm 1.1$ and $2.3 \pm 1.5$ for periods below and above 900~d. 

The gold sample supports this calibration. Comparing companions between 2 and 13~$M_\mathrm{Jup}$ at S/N of 9--13 with those of the same masses at S/N $\geq 13$ gives $\gamma = 2.9 \pm 1.1$, and including S/N of 4--9 gives $3.1 \pm 1.0$, in agreement with the calibration sample even though these companions are planets around earlier-type hosts. Brown dwarfs and low-mass stars in the gold sample give $3.0 \pm 1.4$. 
The correction depends only on S/N, not on companion mass; it raises the means of giant planets more than those of heavier companions only because more of them lie at S/N $< 13$ (Figure~\ref{fig:towers}).
Applied to the gold sample in the joint model of Section~\ref{sec:validation}, the correction raises the means at S/N of 4--9 and 9--13 to 0.40 (0.36--0.46) and 0.44 (0.41--0.48), in line with the values above S/N of 13 (Figure~\ref{fig:injection}). 
We adopt all 1781 companions with S/N $\geq 4$, 290 more than at S/N $\geq 13$. Rather than fixing $\gamma$, we marginalize over it in every fit, using its calibration posterior as the prior, so its uncertainty propagates into all of our results.
Below S/N of 4 the calibration sample is empty, so the 81 companions there are excluded. Nearly all of them (79) have periods of 300--450~d, where $\sigma_\varpi$ is inflated, and their eccentricity posteriors are close to flat, with 68\% credible intervals of median width 0.53 (Figure~\ref{fig:towers}).

However, the companions at S/N of 4--13 are less informative than their numbers suggest. Figure~\ref{fig:towers} shows the eccentricity posterior of every companion, ordered by S/N within eight mass bins. Most giant planets lie near the detection limit: the median S/N is 10 below 4~$M_\mathrm{Jup}$ and 13 at 4--8~$M_\mathrm{Jup}$, and 49\%--80\% of the companions in these bins have S/N $< 13$, whereas the median S/N exceeds 100 above 40~$M_\mathrm{Jup}$. The median width of the 68\% credible interval of an individual eccentricity therefore falls from 0.42--0.45 below 4~$M_\mathrm{Jup}$ to 0.06 at 40--80~$M_\mathrm{Jup}$ and 0.04 at 80--120~$M_\mathrm{Jup}$. For companions between 2 and 13~$M_\mathrm{Jup}$ it is 0.36--0.46 at S/N of 4--13, depending on mass, compared with 0.24--0.31 at S/N $\geq 13$ and 0.67 for a flat posterior.  The few broad posteriors at high S/N in Figure~\ref{fig:towers} mostly belong to orbits longer than the DR4 baseline. Of the 676 companions with S/N $\geq 100$, 71 have 68\% intervals wider than 0.1, and 61 of these have periods above 1940~d, where less than one orbit is observed and the period and eccentricity are correlated. Six of the remaining ten are highly eccentric ($e \approx 0.75$--0.9), with brief periastron passages that are likely sampled by few transits, and none has a period near 1 or 2~yr.

\subsection{Known Radial Velocity Companions}\label{sec:knownrv}

\begin{figure*}[t]
\centering
\includegraphics[width=0.73\textwidth]{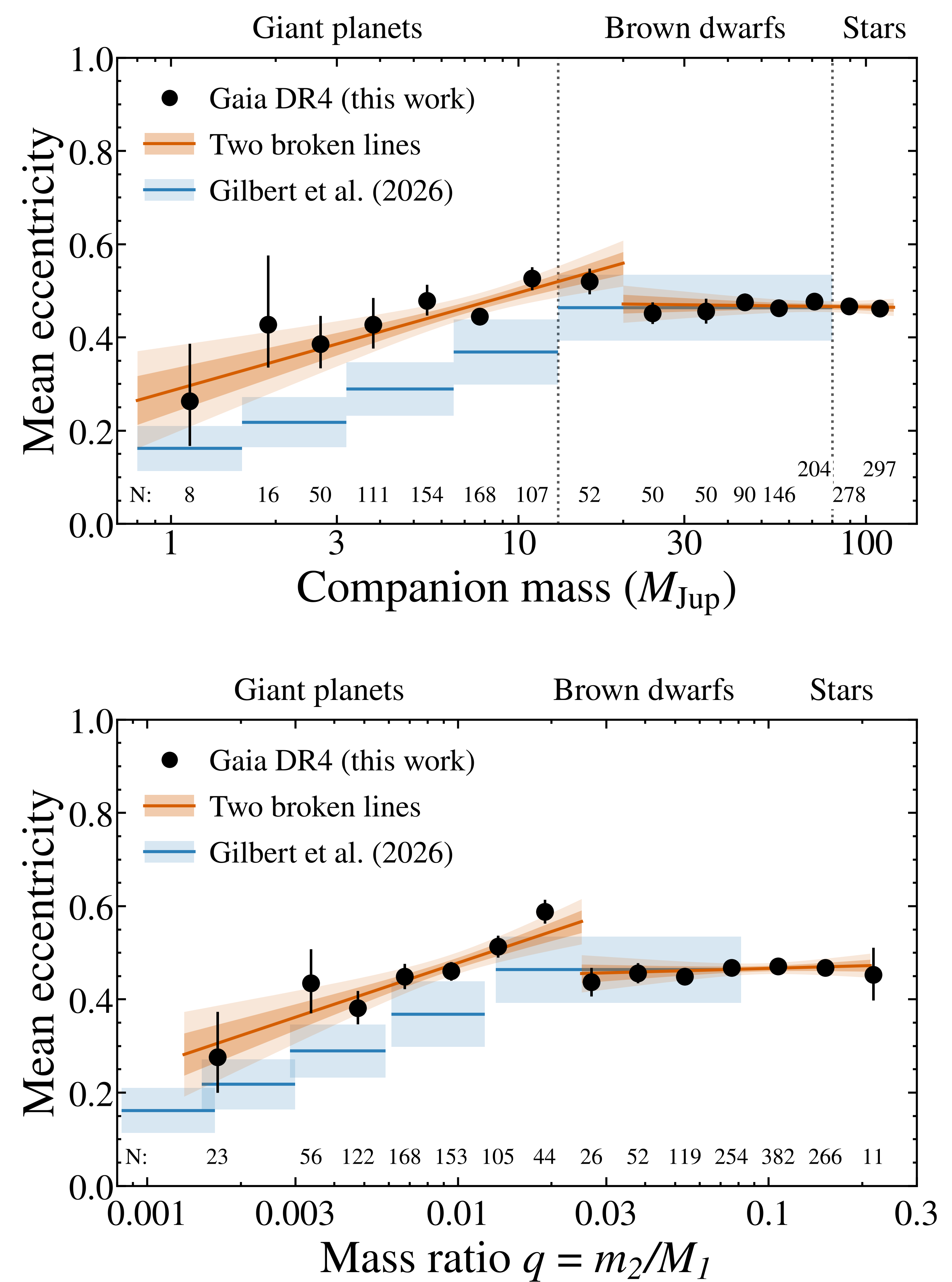}
\caption{Selection-corrected mean eccentricity versus companion mass (top) and mass ratio $q = m_2/M_1$ (bottom) for the 1781 companions of the adopted sample. Black circles show the  bins of Table~\ref{tab:narrow} with 68\% credible intervals; values along the bottom give the number of companions in each bin. Curves and bands show the median and the 68\% and 95\% ranges of the adopted models (Section~\ref{sec:massresults} and Appendix~\ref{sec:breakmodels}), two separate lines in mass and in mass ratio (orange), with breaks at 20~$M_\mathrm{Jup}$ and $q = 0.025$. Blue boxes show the mean eccentricities of RV companions from \citet{Gilbert2026}; in the bottom panel their mass bins are converted to mass ratio with the median host mass of the companions in each bin (1.02~$M_\odot$ overall, compared with 0.77~$M_\odot$ for our sample). Dotted lines mark 13 and 80~$M_\mathrm{Jup}$. The mean eccentricity rises with mass and mass ratio up to the break near 20~$M_\mathrm{Jup}$, whereas the brown dwarfs and stars above it share a nearly constant, slightly lower mean.}
\label{fig:mass}
\end{figure*}

Companions with orbits from RV surveys offer an independent check on our eccentricities. We selected planets and brown dwarfs with RV orbits and periods of 50--8000~d from the Planetary Systems Composite Parameters table of the NASA Exoplanet Archive \citep{PSCompPars, Christiansen2025}. The RV eccentricities have a median uncertainty of 0.01.  
Seventy-five companions have a DR4 astrometric orbit within 15\% of the RV period. 
Their hosts are mostly bright FGK stars (median $G = 7.6$ mag), most of them earlier in spectral type than the G9--M1.5 hosts of the gold sample, so only 12 are in our adopted sample.
We refit their epoch astrometry exactly as for the gold sample, with the period window centered on the DR4 value.

Our periods agree with the RV values (Figure~\ref{fig:knownrv}). Of the 73 fits that converge, 68 return a period within 15\% of the RV period, with a median difference of 2\%. The other five converge to periods 19\%--26\% longer; all have RV periods of 1280--2120~d, comparable to the 5.3~yr DR4 baseline. For the 68 companions with matching periods, the eccentricities agree as well, most closely at high S/N.  At S/N $\geq 20$ our posterior medians agree with the RV eccentricities for 26 companions, with a mean difference of $-0.01 \pm 0.01$, and only one differs from the RV value by more than 0.15.

Gaia's sensitivity also shapes which planets it finds. The 211 RV planets with $m \sin i = 2$--13~$M_\mathrm{Jup}$ and $P = 300$--3500~d have a mean eccentricity of 0.29, but the 30 that DR4 would detect at S/N $\geq 13$ have a mean of 0.36, because Gaia favors the most massive planets on the longest orbits, which are also the most eccentric. Indeed, DR4 recovers eccentric orbits less often than circular ones: among RV planets with predicted S/N $\geq 8$ and $P < 1800$~d, DR4 recovered 35 of 38 with $e < 0.5$ but only 10 of 16 with $e > 0.5$; all but one of the eccentric planets that DR4 missed have a predicted S/N $\geq 13$. The six that were missed are not less massive than the ten that were found, but five of them have $e > 0.6$, compared with two of the ten, and two have periods near 1~yr, where the orbit is partly degenerate with the parallactic motion (Section~\ref{sec:fits}).

\section{Results}\label{sec:results}

\subsection{Eccentricity and Companion Mass}\label{sec:massresults}

\subsubsection{The Full Sample}\label{sec:fullsample}

Figure~\ref{fig:mass} and Table~\ref{tab:narrow} give the selection-corrected mean eccentricity of the adopted sample in narrow bins of companion mass and mass ratio, and Table~\ref{tab:results} in the Appendix lists broader bins, including the values at S/N $\geq 13$ alone. The mean rises with mass, from 0.26 for the eight companions between 0.8 and 1.6~$M_\mathrm{Jup}$ to about 0.52 at 9--20~$M_\mathrm{Jup}$, near the deuterium-burning limit (Section~\ref{sec:bump}). Above 20~$M_\mathrm{Jup}$ it is flat: every bin of brown dwarfs and low-mass stars lies between 0.45 and 0.48, and nothing changes at the hydrogen-burning limit. Together the 138 companions below 4~$M_\mathrm{Jup}$ have $\mu_e = 0.38$, and those at S/N $\geq 13$ alone have 0.35. 
\begin{deluxetable}{lccclcc}
\tabletypesize{\footnotesize}
\tablecaption{Mean Eccentricity versus Companion Mass and Mass Ratio\label{tab:narrow}}
\tablehead{
\colhead{Mass} & \colhead{$N$} & \colhead{$\mu_e$} & \colhead{} & \colhead{$q$} & \colhead{$N$} & \colhead{$\mu_e$} \\
\colhead{($M_\mathrm{Jup}$)} & \colhead{} & \colhead{} & \colhead{} & \colhead{($10^{-3}$)} & \colhead{} & \colhead{}
}
\startdata
0.8--1.6 & 8 & 0.26 (0.17--0.39) & & 1--2.83 & 23 & 0.28 (0.20--0.37) \\
1.6--2.26 & 16 & 0.43 (0.34--0.58) & & 2.83--4 & 56 & 0.44 (0.37--0.51) \\
2.26--3.2 & 50 & 0.39 (0.33--0.45) & & 4--5.66 & 122 & 0.38 (0.35--0.42) \\
3.2--4.56 & 111 & 0.43 (0.38--0.48) & & 5.66--8 & 168 & 0.45 (0.42--0.48) \\
4.56--6.5 & 154 & 0.48 (0.45--0.51) & & 8--11.3 & 153 & 0.46 (0.44--0.48) \\
6.5--9.19 & 168 & 0.44 (0.43--0.46) & & 11.3--16 & 105 & 0.51 (0.49--0.54) \\
9.19--13 & 107 & 0.53 (0.50--0.55) & & 16--22.6 & 44 & 0.59 (0.56--0.61) \\
13--19.7 & 52 & 0.52 (0.49--0.55) & & 22.6--32 & 26 & 0.44 (0.41--0.47) \\
19.7--30 & 50 & 0.45 (0.43--0.48) & & 32--45 & 52 & 0.46 (0.43--0.48) \\
30--40 & 50 & 0.46 (0.43--0.48) & & 45--64 & 119 & 0.45 (0.43--0.47) \\
40--50 & 90 & 0.48 (0.46--0.49) & & 64--90 & 254 & 0.47 (0.46--0.48) \\
50--63 & 146 & 0.46 (0.45--0.48) & & 90--128 & 382 & 0.47 (0.46--0.48) \\
63--80 & 204 & 0.48 (0.46--0.49) & & 128--181 & 266 & 0.47 (0.46--0.48) \\
80--100 & 278 & 0.47 (0.45--0.48) & & 181--260 & 11 & 0.45 (0.40--0.51) \\
100--120 & 297 & 0.46 (0.45--0.47) & & $\cdots$ & $\cdots$ & $\cdots$ \\
\enddata
\tablecomments{Adopted sample of 1781 companions with S/N $\geq 4$, including the empirical low-S/N correction of Section~\ref{sec:snrcal}.  
$\mu_e$ is the median and 68\% credible interval of the mean of the Beta population model.
Mass-ratio bins contain the same companions, with $q = m_2/M_1$. These are the bins shown in Figure~\ref{fig:mass}.}
\end{deluxetable}

\begin{figure}[t]
\centering
\includegraphics[width=\columnwidth]{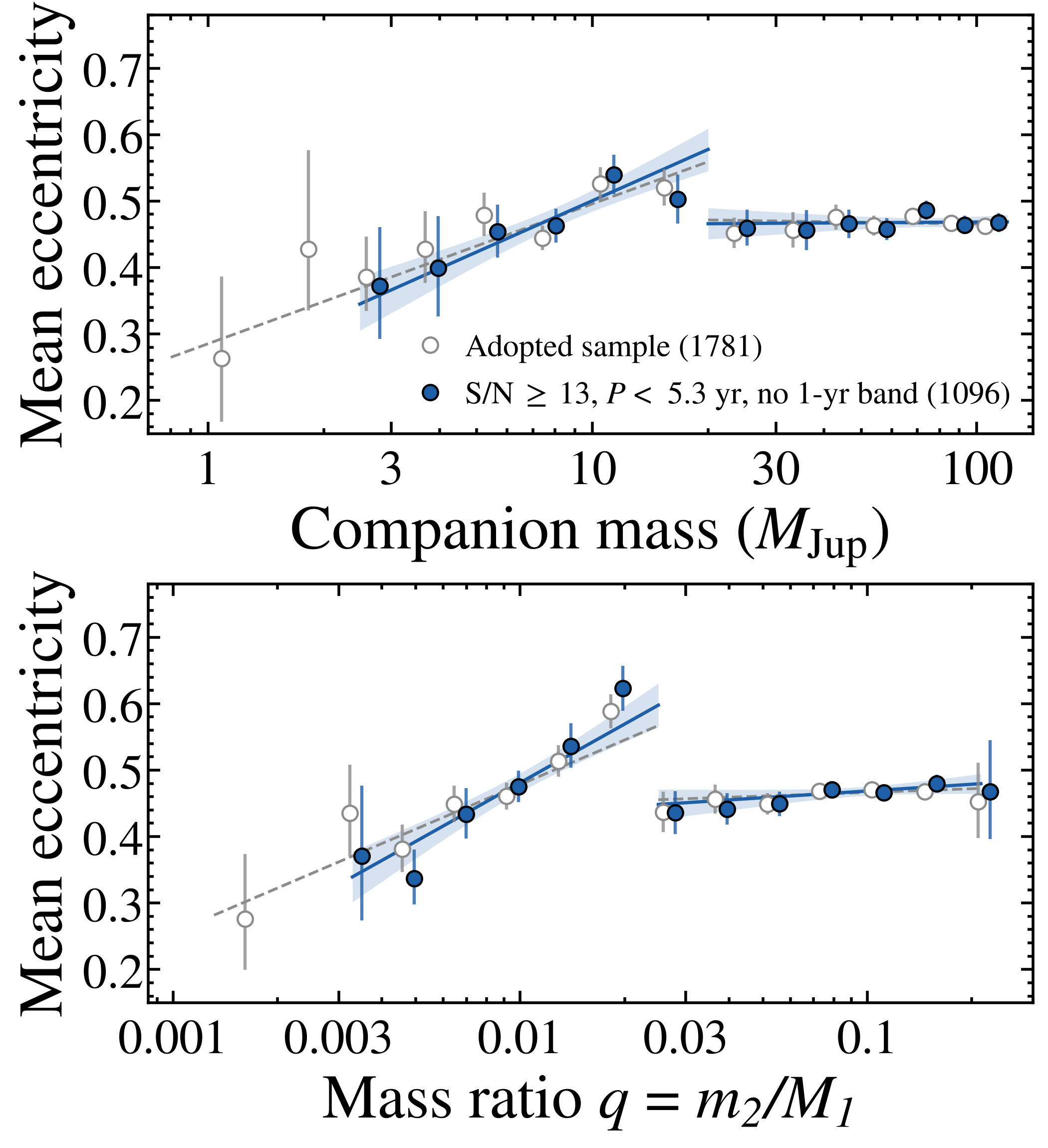}
\caption{Selection-corrected mean eccentricity versus companion mass (top) and mass ratio (bottom) for the adopted sample (open gray circles) and for the conservative subsample of companions with S/N $\geq 13$, periods shorter than the 5.3~yr DR4 baseline, and periods outside 340--400~d (blue circles), in the bins of Table~\ref{tab:narrow}. Lines show the two-line models with breaks fixed at 20~$M_\mathrm{Jup}$ and $q = 0.025$ (Appendix~\ref{sec:breakmodels}): dashed gray for the adopted sample, and solid blue with its 68\% range for the conservative subsample. The conservative subsample reproduces the rise below the break, the drop at the break, and the constant mean above it.}
\label{fig:conservative}
\end{figure}

The picture is the same in mass ratio (Figure~\ref{fig:mass}, bottom): companions below $q \approx 0.006$, about 4.5~$M_\mathrm{Jup}$ for the median host of 0.77~$M_\odot$, have $\mu_e = 0.39$, compared with 0.47 above, and the two variables differ mainly near the deuterium-burning limit (Section~\ref{sec:bump}).
The peak near that limit is more pronounced in mass ratio, where the mean climbs from 0.28 below $q = 0.003$ to 0.59 at $q \approx 0.02$, compared with 0.53 in companion mass (Table~\ref{tab:narrow}).
The low mean of the 0.8--4~$M_\mathrm{Jup}$ companions at S/N $\geq 13$ is robust. It appears in each of the three S/N bins between 13 and 25 (Figure~\ref{fig:snr}), and removing any single companion leaves $\mu_e$ between 0.33 and 0.36.

We fit four models to the mean eccentricity as a function of companion mass and of mass ratio: a constant mean; a plateau that is constant above a free break and linear in $\log m$ or $\log q$ below it; a connected broken line that is linear in $\log m$ or $\log q$ on each side of a break; and two separate lines that allow the mean to jump at the break. We fit the last two both with a fixed break and with the break free, for six fits in all.

We fix the break at 20~$M_\mathrm{Jup}$ in companion mass and at $q = 0.025$ in mass ratio, about 20~$M_\mathrm{Jup}$ for the median host. Both lie at the upper edge of the excess described in Section~\ref{sec:bump}, where the brown dwarf desert begins and the metallicity of the hosts drops (Section~\ref{sec:planetend}). Each model uses the selection-corrected likelihood of the binned fits, with one $\kappa_e$ shared by all 1781 companions and $\gamma$ marginalized over its posterior from the calibration sample (Section~\ref{sec:snrcal}); Appendix~\ref{sec:breakmodels} describes the fits and compares the models (Figure~\ref{fig:breakmodels}). We adopt the two-line model for both companion mass and mass ratio (Figure~\ref{fig:mass}). The mean eccentricity rises to 0.56--0.57 at the break and drops to 0.46--0.47 above it, with no further dependence on mass or mass ratio. The Bayesian evidence favors this model over a constant mean by factors of 2.5 in companion mass and 12 in mass ratio, although in companion mass the BIC does not distinguish it from simpler models (Table~\ref{tab:breakmodels}). Leaving the break free returns a similar mass ratio, $q = 0.022$ (0.021--0.024), whereas in companion mass the break has two nearly equal peaks, near 13 and 20~$M_\mathrm{Jup}$ (Appendix~\ref{sec:breakmodels}). The plateau model gives a similar picture, with a break at $5.5^{+3.8}_{-2.7}$~$M_\mathrm{Jup}$ and a roughly 2$\sigma$ preference over a constant mean.

The lower panels of Figure~\ref{fig:towers} show the full population distributions behind these means. Above 8~$M_\mathrm{Jup}$ every bin is unimodal, with standard deviations of $\sigma_e \approx 0.16$--0.20 and peaks at $e \approx 0.43$--0.53. The brown dwarfs between 20 and 80~$M_\mathrm{Jup}$ and the low-mass stars have nearly the same distribution. Less massive companions differ in shape as well as in mean: their distributions peak at lower eccentricities, near 0.3 at 2--4~$M_\mathrm{Jup}$, similar to the peak that \citet{Blunt2026} find for super-Jupiters. 
The 15 companions between 0.8 and 2~$M_\mathrm{Jup}$ illustrate the selection correction: their stacked posteriors are broad, but because circular orbits like theirs would rarely be detected, the inferred population lies at lower eccentricities, with a large uncertainty. In most bins the stacked posteriors are broader than the population model because each eccentricity is measured with finite precision. 

The results do not depend on S/N. In four broad ranges of companion mass, the mean does not change above S/N of 13, and below it the low-S/N correction restores the uncorrected means to their values at higher S/N (Figure~\ref{fig:snr}); because the correction was calibrated on companions outside the gold sample, this is an independent check. The adopted means also agree with those at S/N $\geq 13$ alone (Figure~\ref{fig:allsnr}), to within 0.02 in all but two of the narrow bins. Without the correction, the low-S/N companions would instead lower the means by up to 0.05, most strongly for planets below 6.5~$M_\mathrm{Jup}$, and exaggerate the decline at low masses.

\subsubsection{A Conservative Subsample}\label{sec:conservative}

To test whether our results depend on the companions that are hardest to measure, we repeated the analysis for a conservative subsample of the adopted companions. It keeps only those with S/N $\geq 13$, where the empirical correction of Section~\ref{sec:snrcal} does not apply; with fitted periods shorter than the 5.3~yr DR4 baseline, where recovery is highest (Section~\ref{sec:eccmeasure}); and with periods outside 340--400~d, where the orbit is partly degenerate with the parallactic motion (Section~\ref{sec:fits}). Of the 1781 adopted companions, 1096 remain: 239 giant planets, 435 brown dwarfs, and 422 low-mass stars. These cuts leave 24 of the 138 companions below 4~$M_\mathrm{Jup}$ and none below 2.4~$M_\mathrm{Jup}$, and the band near 1~yr removes 36 companions, all of them brown dwarfs or stars.

Figure~\ref{fig:conservative} compares the selection-corrected means of this subsample with those of the adopted sample. Results are consistent with the full sample.  The mean of the 4--120~$M_\mathrm{Jup}$ companions changes by less than 0.003, and brown dwarfs and low-mass stars remain indistinguishable. Companions below 4~$M_\mathrm{Jup}$, or below $q = 0.0057$, continue to have low eccentricities in the conservative subsample (0.33 and 0.35, compared with 0.38 and 0.39 in the broader sample). The decline at low masses therefore does not come from the empirical correction or from orbits longer than the baseline. The excess near the deuterium-burning limit (Section~\ref{sec:bump}) is also high, with $\mu_e = 0.53$ at 9.2--19.7~$M_\mathrm{Jup}$ and 0.62 at $q = 0.016$--0.0225 (compared with 0.52 and 0.59 in the adopted sample), although with fewer companions it is less significant.

\subsection{An Eccentricity Excess near the Deuterium-burning Limit}\label{sec:bump}

Companions between about 9 and 20~$M_\mathrm{Jup}$ are more eccentric than those on either side (Figure~\ref{fig:mass} and Table~\ref{tab:narrow}): the 159 companions spanning 9.2--19.7~$M_\mathrm{Jup}$ have $\mu_e = 0.52$, compared with 0.44 for the giant planets between 6.5 and 9.2~$M_\mathrm{Jup}$ and 0.45 for the brown dwarfs between 19.7 and 40~$M_\mathrm{Jup}$. The excess is sharper in mass ratio, 
where the 44 companions with $q = 0.016$--0.0225, about 13--18~$M_\mathrm{Jup}$ for the median host, reach $\mu_e = 0.59$ before the means return to the plateau of 0.47.  
This excess near the brown dwarf desert lies 3.0$\sigma$ above the mean in companion mass and 4.5$\sigma$ in mass ratio, and it rests on about 160 companions. Its location matches an expectation: the rise of eccentricity with planet mass in RV surveys \citep{Gilbert2026, Blunt2026} points to the most massive giant planets as the companions most likely to depart from the population mean. To test how often an excess this large would arise by chance somewhere in the mass range---a distinct question given our expectations of where it would appear---we shuffled the masses among the companions 2000 times (20,000 times in mass ratio) and searched each shuffled sample for the window 0.15--0.3~dex wide, above 6.5~$M_\mathrm{Jup}$ (or $q = 0.008$), with the largest departure from the mean. A departure at least as large as the observed one appears in 10\% of the shuffled samples in mass and 0.11\% in mass ratio, corresponding to global significances of 1.6$\sigma$ and 3.3$\sigma$. Section~\ref{sec:nature} discusses the possible origin of the excess.
Note that the excess does not appear to originate from our fitting or correction pipeline. It is present in the DPAC catalog eccentricities, in both halves of the sample divided by period and by host mass, and at S/N of both 13--30 and above 30, and it persists at S/N $\geq 13$ alone, where the low-S/N correction may be ignored. 

\subsection{Host Metallicity, Host Mass, and Orbital Period}\label{sec:splits}

\begin{figure*}[p]
\centering
\includegraphics[width=0.95\textwidth]{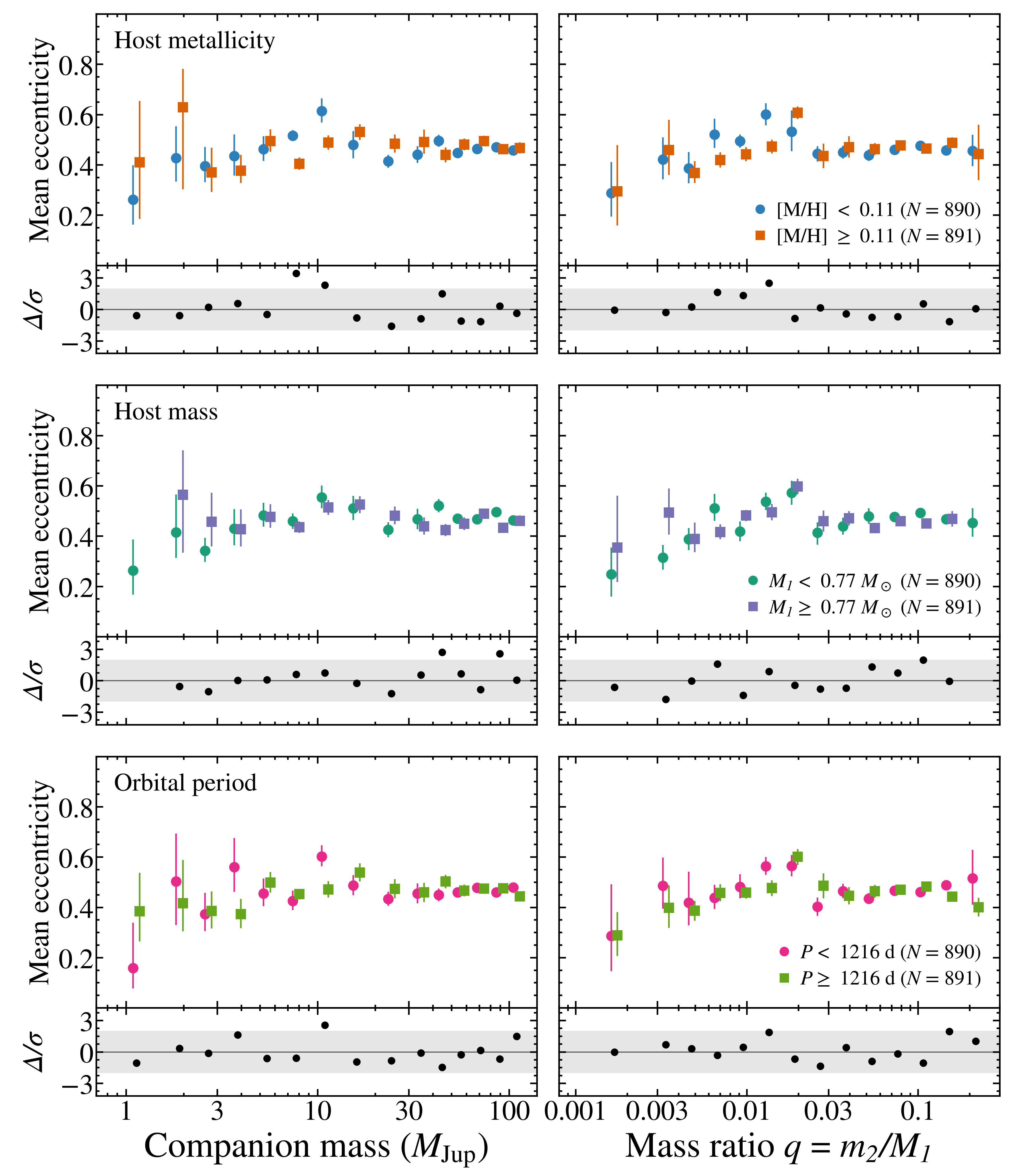}
\caption{Selection-corrected mean eccentricity versus companion mass (left) and mass ratio $q = m_2/M_1$ (right) for the adopted sample divided at the median host metallicity (GSP-Spec [M/H] $= 0.11$; top), host mass (0.77~$M_\odot$; middle), and orbital period (1216~d; bottom). Points show the narrow bins of Figure~\ref{fig:mass} and Table~\ref{tab:narrow}, offset slightly for clarity, with 68\% credible intervals; the legends give the number of companions in each half. The smaller panels give the difference between the two halves in each bin (the first half in the legend minus the second) in units of its combined uncertainty, and the gray bands mark $\pm 2\sigma$.}
\label{fig:splits}
\end{figure*}

\begin{figure}[t]
\centering
\includegraphics[width=\columnwidth]{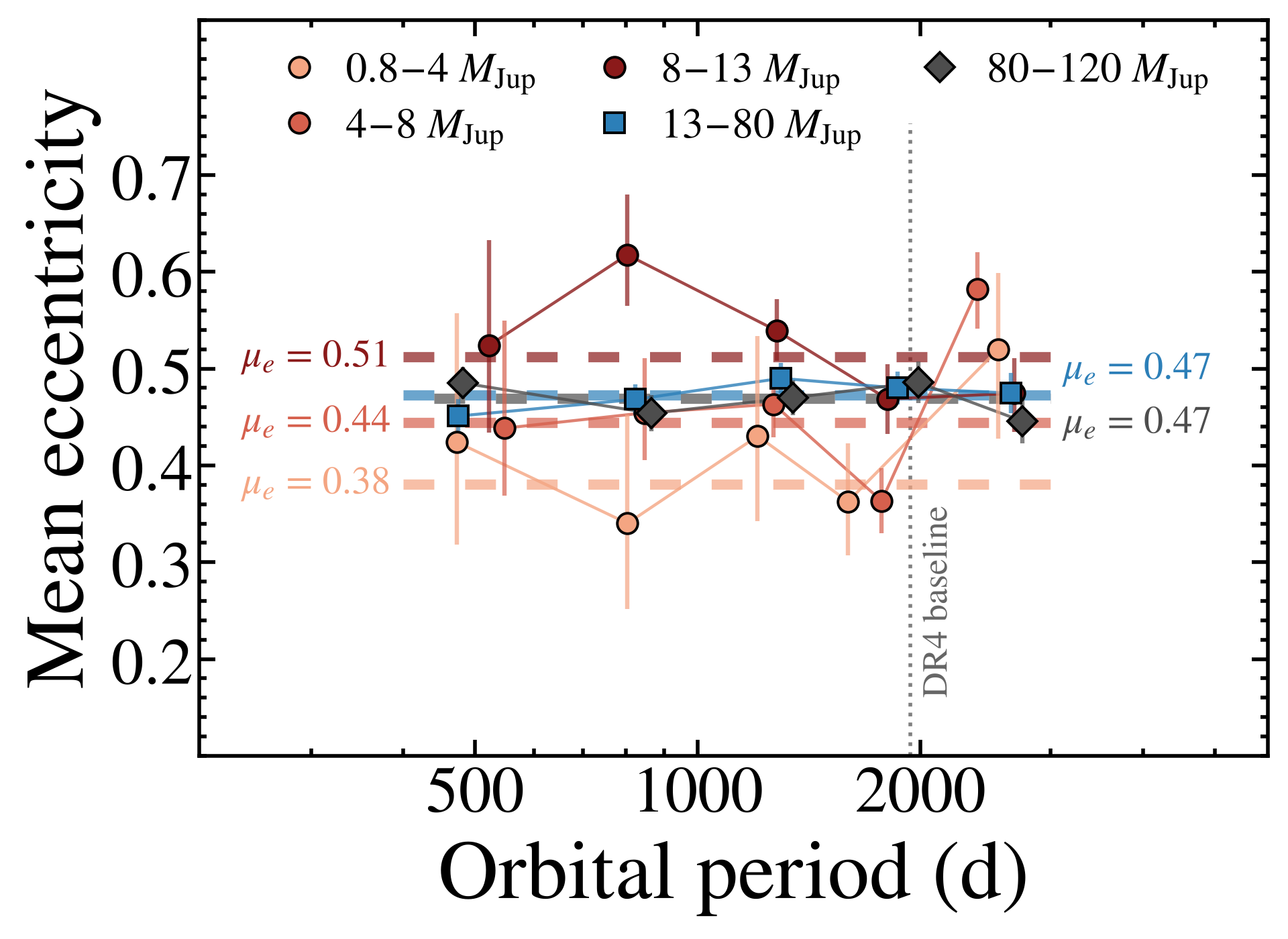}
\caption{Selection-corrected mean eccentricity versus orbital period for the adopted sample, for giant planets in three mass ranges, 0.8--4, 4--8, and 8--13~$M_\mathrm{Jup}$ (circles, from light to dark red), brown dwarfs (13--80~$M_\mathrm{Jup}$; blue squares), and low-mass stars (80--120~$M_\mathrm{Jup}$; gray diamonds) in five bins of fitted period from 300 to 3500~d. Points are plotted at the median period of each bin, offset slightly for clarity, with 68\% credible intervals. Dashed lines show a constant mean fitted to each mass range across all five bins, with its value labeled. The DR4 baseline is shown with a dotted line.}
\label{fig:eperiod}
\end{figure}

Figure~\ref{fig:splits} divides the sample in half by host metallicity, host mass, and orbital period. In each case the two halves share the same plateau above about 4~$M_\mathrm{Jup}$ to within 0.02, in both companion mass and mass ratio. Six bins differ by more than 2$\sigma$, compared with about four expected by chance. The largest difference, about 3.5$\sigma$, is at 6.5--9.2~$M_\mathrm{Jup}$, where companions of metal-poor hosts are more eccentric. Companions of metal-poor hosts are also more eccentric at 9.2--13~$M_\mathrm{Jup}$ (2.3$\sigma$), within the excess of Section~\ref{sec:bump}.
With the calibrated [M/H] from the GSP-Spec analysis of the DR4 RVS spectra \citep{Palicio2026}, the plateaus for metal-poor and metal-rich hosts differ by only $0.005 \pm 0.011$, and companions below 4~$M_\mathrm{Jup}$ give $0.39 \pm 0.05$ and $0.36 \pm 0.05$; allowing for errors in [M/H], the plateaus exclude a true difference larger than about 0.04. Ground-based spectroscopic [Fe/H] for a quarter of the hosts, from SWEET-Cat \citep{Sousa2021}, \citet{Brewer2016}, PASTEL \citep{Soubiran2016}, GALAH \citep{Buder2021, Buder2025}, APOGEE \citep{Abdurrouf2022}, \citet{Gaidos2014}, and LAMOST \citep{Luo2022}, gives the same result and reproduces the metallicity step of Section~\ref{sec:nature}, but includes too few companions between 6.5 and 13~$M_\mathrm{Jup}$ (67) to test the differences in those bins.

Figure~\ref{fig:eperiod} shows the mean eccentricity versus fitted period. Brown dwarfs and low-mass stars show no trend. For giant planets, a constant mean in each mass range rises from 0.38 at 0.8--4~$M_\mathrm{Jup}$ to 0.51 at 8--13~$M_\mathrm{Jup}$.

\section{Discussion}\label{sec:discussion}

\begin{figure*}[t]
\centering
\includegraphics[width=\textwidth]{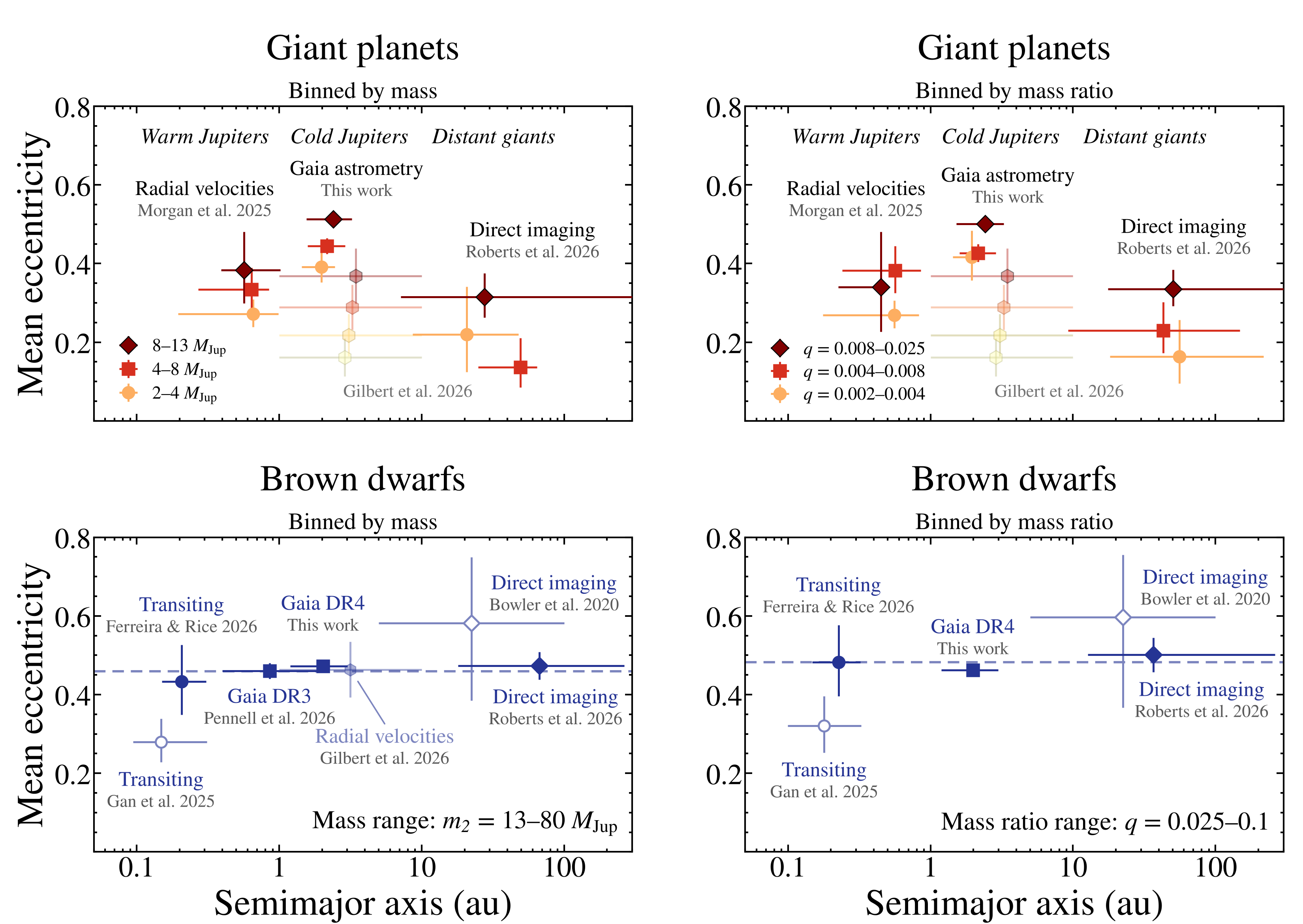}
\caption{Mean eccentricity versus semimajor axis for giant planets (top) and brown dwarfs (bottom), binned by companion mass (left) and by mass ratio $q = m_2/M_1$ (right). Labels give the detection method and the source of each sample. Giant planets are binned at 2--4, 4--8, and 8--13~$M_\mathrm{Jup}$ ($m \sin i$ for the RV sample) or at $q = 0.002$--0.025, and brown dwarfs span 13--80~$M_\mathrm{Jup}$ or $q = 0.025$--0.1, with the transiting sample of \citet{Ferreira2026} limited to $P \geq 16$~d.  In mass ratio, the \citet{Bowler2020} point is their $q = 0.01$--0.2 subsample, and the published mean of \citet{Pennell2026} is shown only in mass. In mass, faint hexagons show the RV means of \citet{Gilbert2026} for companions at 1--10~au, binned at 0.8--1.6, 1.6--3.2, 3.2--6.5, 6.5--13, and 13--80~$M_\mathrm{Jup}$. The dashed lines mark the average of the filled brown dwarf points (0.46 in mass and 0.48 in mass ratio). Open symbols are excluded from these averages: the sample of \citet{Gan2025} includes short-period systems that tides have likely circularized, and \citet{Roberts2026} supersede \citet{Bowler2020} at wide separations.}
\label{fig:sep}
\end{figure*}

\subsection{Comparison with Other Surveys}\label{sec:compare}

\subsubsection{Radial Velocity Planets at the Same Separations}\label{sec:comparerv}

Our results agree with the RV picture in one respect and differ in another. Like \citet{Gilbert2026} and \citet{Blunt2026}, we find that the least massive giant planets are less eccentric than heavier companions. The broad bin sizes of Table~\ref{tab:results} match those of \citet{Gilbert2026} below 13~$M_\mathrm{Jup}$ and compare the two directly, and Figure~\ref{fig:mass} shows their means alongside ours. For brown dwarfs the two agree, but below 13~$M_\mathrm{Jup}$ our means are higher in every bin we constrain, by 0.11--0.17, or 1.5--2.7$\sigma$ (Figure~\ref{fig:mass} and Table~\ref{tab:results}). 

The two samples overlap in separation but are not identical: their companions lie at 1--10~au and ours at $\approx$1--4~au. Below 1.6~$M_\mathrm{Jup}$, where their sample is well populated, we have only eight companions. The mean eccentricity therefore rises with mass in both samples, but in ours it reaches the brown dwarf value by about 5~$M_\mathrm{Jup}$. \citet{Blunt2026}, who divided their sample near 3~$M_\mathrm{Jup}$, found that super-Jupiters of 3--20~$M_\mathrm{Jup}$ peak at $e \approx 0.3$. The change near 4~$M_\mathrm{Jup}$ coincides with the division that \citet{Ribas2007} identified in minimum masses from RV surveys, which now appears in true masses from astrometry.

Several factors could explain the offset between the Gaia and RV means at a given planet mass. 
First, the two samples contain different mixtures of planets. Our selection term corrects for the dependence of detection on eccentricity, but not for Gaia's preference for the most massive planets on the longest orbits, which within each bin are also the most eccentric. Among RV planets between 2 and 13~$M_\mathrm{Jup}$ at 300--3500~d, those that DR4 would detect are more eccentric by 0.07 on average (Section~\ref{sec:knownrv}), so part of the difference reflects which planets each method finds rather than an error in either measurement.
Second, the gold sample contains only single-Keplerian solutions, so it excludes systems in which Gaia detects a second companion, whereas the RV sample includes multi-planet systems; in the California Legacy Survey, giant planets that appear single extend to higher eccentricities than those with giant companions \citep{Rosenthal2024}. Third, our hosts are K and early M dwarfs (median 0.77~$M_\odot$), whereas those of the California Legacy Survey \citep{Rosenthal2021} have a median mass of 1.02~$M_\odot$. If excitation depends on the mass ratio, a 4~$M_\mathrm{Jup}$ companion to one of our hosts corresponds to a $\approx$5.2~$M_\mathrm{Jup}$ companion to a solar-mass star, although with the slope we measure this shift accounts for only about 0.03 of the difference. Finally, near-equal-mass binaries that pass the dark-companion criteria would contaminate the planet bins with stellar eccentricities, but at the expected contamination of about 1\% (Section~\ref{sec:caveats}) they would raise the means by less than 0.01. 
The RV comparison has limits of its own, with about 14 companions per bin on average and true masses for many systems that rest on RVs alone \citep{Gilbert2026}. RV follow-up of the gold sample planets, or a larger Gaia sample of FGK hosts, would separate these effects.

\subsubsection{Giant Planets from 0.1 to 1000~au}\label{sec:comparesep}

Comparisons at other separations place these results in a broader context. We applied our population model to warm Jupiters at 0.1--1~au from the uniform RV refits of \citet{Morgan2025} and to imaged planets at 3--850~au from the compilation of \citet{Roberts2026}, in three mass bins of 2--4, 4--8, and 8--13~$M_\mathrm{Jup}$ (Figure~\ref{fig:sep}). For these samples we approximate each eccentricity posterior with a two-sided Gaussian that matches the published value and uncertainties, use $m \sin i$ for the warm Jupiters, and apply no selection correction. 
For the mass-ratio bins we take the host masses of the warm Jupiters from the NASA Exoplanet Archive \citep{PSCompPars, Christiansen2025} and those of the other samples from their compilations.
This reproduces the published population means of the full samples. All 200 warm Jupiters give $\mu_e = 0.26$, the same as the mean of the Beta distribution of \citet{Morgan2026} ($\alpha = 1.00$, $\beta = 2.79$), and imaged planets below 12~$M_\mathrm{Jup}$ give $\mu_e$=0.22, compared with 0.17--0.21 from \citet{Roberts2026}.

The most consistent pattern in Figure~\ref{fig:sep} is a rise in mean eccentricity with planet mass, among both the warm Jupiters and our companions. The imaged planets are too few to trace a trend on their own, although their most massive bin is also their most eccentric. In all three regimes the 8--13~$M_\mathrm{Jup}$ planets are the most eccentric. 
The shapes of the distributions change along with their means. Warm Jupiters and the less massive imaged planets peak at $e = 0$, whereas our companions above 4~$M_\mathrm{Jup}$ have unimodal distributions that peak near $e \approx 0.4$--0.5, like the brown dwarfs and low-mass stars in our sample. Nearly circular orbits are common among the warm Jupiters and distant giants but rare among our cold Jupiters above 4~$M_\mathrm{Jup}$.

At a given planet mass, however, the mean eccentricity peaks at 1--4~au (Figure~\ref{fig:sep}, top). Our cold Jupiters are more eccentric than warm Jupiters by about 0.1 in every mass bin, and the imaged planets are the least eccentric of the three. This ordering is expected if planet--planet scattering sets their eccentricities. Close to the star, where orbital speeds approach the planets' escape speeds, close encounters more often end in collisions, which leave the merged planet on a nearly circular orbit; farther out, they more often end in ejections, which leave the survivor eccentric \citep{Petrovich2014}. The same ratio of escape speed to orbital speed grows with planet mass, which would also account for the rise with mass in each regime (Section~\ref{sec:nature}). These separations also mark the peak in giant planet occurrence, which rises by a factor of about four near 1~au and appears to fall beyond about 10~au \citep{Fulton2021}. The most dynamically excited giant planets therefore lie where giant planets are most common, and where a planet is most likely to have had neighbors to scatter.

Warm Jupiters orbiting metal-rich stars are also more eccentric \citep{Dawson2013, Morgan2026}. We see no such trend with either Gaia GSP-Spec or ground-based spectroscopic metallicities (Section~\ref{sec:splits}). At wider separations the division appears at a higher mass. \citet{Bowler2020} and \citet{Roberts2026} find that imaged companions below about 12--15~$M_\mathrm{Jup}$ at tens of au have eccentricities concentrated near zero, whereas we find that companions between 4 and 13~$M_\mathrm{Jup}$ at 1--4~au are as eccentric as brown dwarfs. 
If the change in eccentricity marks a change in formation channel, the mass at which it occurs would have to depend on separation. If instead it reflects dynamical excitation, that excitation must be more common at a few au than at tens of au. Our results favor excitation. At 1--4~au, giant planets are common enough to have had neighbors and far enough from their stars that close encounters tend to end in ejections rather than mergers, so this is where scattering should be most effective. The hosts of our 4--23~$M_\mathrm{Jup}$ companions are also metal-rich, consistent with formation in a disk rather than like binary stars (Section~\ref{sec:nature}).

\subsubsection{Brown Dwarfs across Separation}\label{sec:comparebd}

Closer in, the picture for transiting brown dwarfs is mixed. \citet{Gan2025} found planet-like eccentricities for long-period transiting brown dwarfs at 0.1--1.5~au, whereas \citet{Subjak2026} found that they resemble low-mass stellar binaries once tidally affected systems are set aside; \citet{Vowell2025} found no change in eccentricity near 42~$M_\mathrm{Jup}$. Our brown dwarfs lie beyond the reach of tides and have the same mean eccentricity as low-mass stellar companions, in line with the latter two studies. Applying our model to the 19 transiting brown dwarfs of \citet{Gan2025} gives a mean of 0.28, but the eight with $P \geq 16$~d in the sample of \citet{Ferreira2026} give 0.43, and the 40 imaged brown dwarfs of \citet{Roberts2026} give 0.47. 
Outside the reach of tides, then, the mean eccentricity of brown dwarfs changes little from $\approx$0.2~au to tens of au (Figure~\ref{fig:sep}, bottom), unlike that of giant planets. Altogether, the two populations appear to follow different routes: dynamical excitation shapes the eccentricities of giant planets, whereas brown dwarfs retain the eccentricities they had at formation.

\subsection{Nature or Nurture?}\label{sec:nature}

\subsubsection{Two Origins, Similar Eccentricities}\label{sec:puzzle}

The smooth rise in eccentricity with planet mass, which reaches and then exceeds the brown dwarf level, is puzzling if giant planets and brown dwarfs have different origins. 
Giant planets that grow by core accretion are expected to begin on nearly circular orbits, because the gas disk keeps the eccentricities of planets up to about a Jupiter mass small \citep{Goldreich2003, Duffell2015}, so their eccentricities are acquired later, most plausibly through scattering by other planets \citep{Rasio1996, Chatterjee2008}. The disk can, however, excite the orbits of more massive planets, a possibility we return to in Section~\ref{sec:excitation}.
Either way, their eccentricities are acquired after formation; in this sense they reflect ``nurture.''
Brown dwarf companions are thought to form instead like binary stars, through the fragmentation of a collapsing core or a massive disk, and to inherit their eccentricities at birth \citep{Bate2012, Ma2014}; their eccentricities reflect ``nature.'' Two populations with such different histories would not be expected to share a distribution, so massive giant planets might appear as a mixture of dynamically cold and excited orbits, distinct from the brown dwarfs above them. Instead, the mean eccentricity rises smoothly with mass, with no sign of separate cold and excited components: above about 4~$M_\mathrm{Jup}$ each bin has a single broad peak, like the distributions of brown dwarfs and low-mass stars (Figure~\ref{fig:towers}), and the companions between 9 and 20~$M_\mathrm{Jup}$ are more eccentric than those on either side (Section~\ref{sec:bump}).

The flat sequence above 20~$M_\mathrm{Jup}$ agrees with \citet{Pennell2026}, who found that brown dwarf companions with Gaia DR3 orbits have eccentricities like those of stellar companions at similar periods, with no trend in companion mass. One possibility is that most companions above a few Jupiter masses form like binary stars, as \citet{Ribas2007} proposed. Host metallicity offers a clue. In our sample, hosts of 4--23~$M_\mathrm{Jup}$ companions are about 0.15~dex more metal-rich than those of heavier companions, reproducing the step near 23~$M_\mathrm{Jup}$ reported by \citet{Segransan2026} and close to the transition at $\approx$25~$M_\mathrm{Jup}$ that \citet{Giacalone2026} inferred from the metallicities of RV hosts, yet the eccentricities change near 4~$M_\mathrm{Jup}$. If the metallicity step traces formation in a disk, then companions between 4--23~$M_\mathrm{Jup}$ are disk-born objects whose orbits were later excited, which favors nurture over nature for the giant planets.

If massive giant planets and brown dwarfs form in different ways, why are their eccentricity distributions so similar?
 Three effects could account for this similarity. First, our measurements cannot easily separate the two populations: individual eccentricities at S/N of 13--40 have typical uncertainties of 0.09--0.18, and a single Beta distribution fit to a mixture of a low-eccentricity component and a broad one has a mean that simply tracks the mixing fraction. A mean that rises smoothly with mass is what a mixture would produce if the fraction of excited or binary-like companions grew steadily with mass. Second, the two processes need not leave distinct signatures. Planet--planet scattering produces broad eccentricity distributions \citep{Chatterjee2008}, and so does binary star formation at periods of a few years \citep{Moe2017}, so a dynamically relaxed population of planets can resemble a primordial population of binaries. Even the eccentricities of close binaries may be raised early by their surroundings: \citet{Wu2025} find that binaries within a few au share one distribution, with a mode near 0.3 from M to A stars, and attribute it to excitation by circumbinary disks or to the scattering and ejection of brown dwarfs. 
 Third, the boundary between the two channels need not lie at 13~$M_\mathrm{Jup}$. \citet{Ma2014} found that the eccentricities of the less massive brown dwarf companions point to formation by disk fragmentation, a channel that can also produce super-Jupiters, and the metallicity step near 23--25~$M_\mathrm{Jup}$ \citep{Segransan2026, Giacalone2026} suggests a fairly sharp transition at about that mass. A division at the deuterium-burning limit would then place disk-born companions between 13 and 23~$M_\mathrm{Jup}$ among the brown dwarfs.
 Nor are brown dwarf eccentricities necessarily primordial, because companions that form in small multiple systems are reshaped by early dynamical interactions \citep{Bate2012}.

\subsubsection{Excitation That Grows with Mass}\label{sec:excitation}

If nurture sets the eccentricities of giant planets, excitation must become more effective, or more common, as planet mass grows, and several processes behave this way. In scattering, a planet's escape speed rises relative to its orbital speed as its mass grows, so close encounters between massive planets more often end in ejection than in collision and leave the survivor on an eccentric orbit; \citet{Dong2026} showed that this reproduces the rise of eccentricity with mass among warm Jupiters. The disk can also contribute, and its effect grows with planet mass. In hydrodynamic simulations, Jupiter-mass planets reach eccentricities of only about 0.07 \citep{Duffell2015}, whereas planets above roughly 5--20~$M_\mathrm{Jup}$ open gaps wide enough to escape the corotation resonances that damp eccentricity, and their eccentricities grow \citep{Papaloizou2001, Goldreich2003, Kley2006, Ragusa2018}. Planets between 1 and 30~$M_\mathrm{Jup}$ inside the inner cavity of a disk can reach 0.65--0.75 \citep{Romanova2023}, and a dispersing eccentric disk can raise a planet's eccentricity to 0.1--0.6 through a secular resonance \citep{Li2023}. Three-dimensional simulations find weaker growth for planets of a few Jupiter masses \citep{Dunhill2013}, so the size of the effect remains uncertain. 
Both processes depend on the mass ratio rather than on the planet mass alone, and the rise with mass largely persists when the samples are binned by mass ratio (Figure~\ref{fig:sep}, right).

The conditions that build one massive planet may also build its scattering partner. Disks massive and metal-rich enough to form super-Jupiters are likely to form several giant planets, as the higher eccentricities of warm Jupiters around metal-rich stars suggest \citep{Dawson2013}, whereas a disk that forms a single giant planet may leave it on a nearly circular orbit. The eccentric survivor of such an instability would often appear to be alone, because its partner has been ejected or lies beyond the reach of RV and Gaia observations. 
Among RV planets as a whole, those in multi-planet systems are somewhat less eccentric than those that appear single \citep{Wright2009}. In the California Legacy Survey, the eccentricities of single giant planets extend to 0.77 at the 90th percentile, compared with 0.47 for giants with giant companions \citep{Rosenthal2024}, as expected if some single giants are the survivors of scattering. The imaged multi-planet systems are also much less eccentric than single imaged planets (Section~\ref{sec:compare}).
We find no such difference, however, for RV planets between 2 and 13~$M_\mathrm{Jup}$ at 300--3500~d (0.29 in both cases), and our sample shows no dependence of the mean eccentricity of the plateau on host metallicity with either Gaia GSP-Spec or ground-based spectroscopic metallicities (Section~\ref{sec:splits}). For K and M dwarf hosts, either disk mass matters more than metallicity or any dependence is smaller than about 0.04 in mean eccentricity.

\subsubsection{How Unusual is Jupiter?}\label{sec:jupiter}

Jupiter stands out from the cold Jupiters in our sample. At 5.2~au, just beyond the separations we probe, it has an eccentricity of only 0.048. The distribution we infer for cold Jupiters of 2--4~$M_\mathrm{Jup}$ places 4.0\% of them below this value, compared with 14\% for warm Jupiters of the same mass. Jupiter is less massive than all but two of our companions, however, and its mass ratio of $9.5 \times 10^{-4}$ lies just below our smallest ($1.3 \times 10^{-3}$). Extrapolating the two-line model in mass ratio to Jupiter gives a mean of 0.25 (0.20--0.30), so a nearly circular orbit is less unusual for a planet of its mass ratio than for the super-Jupiters that dominate our sample, although it still lies in the low-eccentricity tail. The Solar System probably did pass through an instability, but one in which Jupiter and Saturn scattered the ice giants rather than each other, which raised their eccentricities only to their present values of about 0.05 \citep{Tsiganis2005, Nesvorny2012}. If scattering among giant planets sets the eccentricities of cold Jupiters, the Solar System escaped its most violent form, perhaps because its disk formed only one planet as massive as Jupiter.

\subsubsection{The End of the Planetary Sequence}\label{sec:planetend}

The excess at 9--20~$M_\mathrm{Jup}$ (Section~\ref{sec:bump}), if real, adds a further constraint. A mixture of a dynamically cold population and a binary-like one has a mean between those of its components, so it cannot produce companions that are more eccentric than both the giant planets below them and the brown dwarfs above them. An excess instead requires companions whose eccentricities exceed those of binaries. One possibility is that it marks the upper end of the disk-born population. The metallicity step near 23--25~$M_\mathrm{Jup}$ \citep{Segransan2026, Giacalone2026} suggests that formation in a disk extends to about this mass, and the processes described above grow more effective with the planet-to-star mass ratio, so the most massive disk-born companions could be the most strongly excited before the population gives way to the brown dwarf desert. The excess is sharper in mass ratio than in companion mass, which points the same way. 
The mean eccentricity of the companions below the break rises steadily with $q$, crosses the level of the brown dwarfs and stars near $q \approx 0.008$, and peaks at the break (Figure~\ref{fig:mass}), where the number of companions per bin falls by a factor of about four (Table~\ref{tab:narrow}), even though Gaia's sensitivity rises with $q$. 

This mass ratio lies near the onset of the brown dwarf desert, although where the desert begins depends on how it is defined. In the California Legacy Survey, the giant-planet mass function gives way to the desert at $q \approx 0.013$--0.02 \citep{VanZandtBowler2026}. A large astrometric census of about 63,000 stars finds the same depletion near $q \approx 0.02$ from M dwarfs to B stars, which \citet{Thompson2026} interpret as the boundary between two populations that plausibly formed in different ways, and microlensing reveals a similar truncation of the giant-planet mass-ratio distribution around low-mass stars \citep{Zhang2025}.
Above the break, brown dwarfs and stars share one mean eccentricity, which does not depend on mass ratio. 
In this reading the excess is not a separate feature but the end of the planetary sequence, and the resemblance between giant planets above about 4~$M_\mathrm{Jup}$ and brown dwarfs takes on a different meaning. If the two populations converged, the mean eccentricity of giant planets would rise toward the brown dwarf level and then stay there, as expected if the most massive planets increasingly formed like binary stars. Instead, the planetary sequence passes through that level near $q \approx 0.008$ and keeps rising until the planet population ends, so the two sequences cross rather than join. Giant planets near the crossing share the mean eccentricity of brown dwarfs, but they follow a different trend with mass ratio and plausibly have a different history.
Imaged companions also change character near the deuterium-burning limit \citep{Roberts2026}, although there the change separates nearly circular planets from eccentric brown dwarfs rather than producing a peak. 

Altogether, the simplest interpretation is that nurture dominates below the break: the eccentricities of disk-born companions keep rising with mass ratio until that population ends, and brown dwarfs and stars form a separate, flat sequence above it. Several tests are now possible. A mixture model with a dynamically cold component and a brown-dwarf-like component would show whether the fraction of excited companions rises smoothly with mass or changes abruptly. If scattering is responsible, eccentric super-Jupiters should more often have distant companions, which RV monitoring and the longer baseline of the final Gaia data release can reveal. The DR4 solutions with accelerations or second orbits can also test directly whether systems that still host additional companions have less eccentric inner orbits.
Finally, if nurture sets the eccentricities of giant planets, they should grow with age, whereas those of brown dwarfs, set at formation, should not. Cold Jupiters orbiting young stars should then be less eccentric than those in the field, while young and old brown dwarf companions should share one distribution. Because disks act only while gas remains, an increase in eccentricity with age would point to scattering, whereas young cold Jupiters that are already as eccentric as old ones would favor excitation by the disk. Gaia DR4 orbits of companions to members of young moving groups can test this directly.

\subsection{Caveats and Prospects}\label{sec:caveats}

Two effects could make giant planets appear more eccentric than they are, and both would move them toward the brown dwarfs. First, unresolved binaries of nearly equal brightness produce small photocenter orbits and can masquerade as low-mass dark companions; \citet{Pennell2026} found that about 70\% of the candidate brown dwarf companions among Gaia DR3 orbits were likely near-twin binaries. 
The gold sample requires a high probability that the companion is dark (Section~\ref{sec:sample}), and for G9--M1.5 hosts this cut leaves an expected contamination by bright companions of only 1.3\% \citep[][Section~3.4.1]{Segransan2026}. 
Any remaining impostors would have stellar eccentricities, with a mean of 0.47, but at this level they would raise the means of the planet bins by less than 0.01. Accounting for the difference from the RV planets of \citet{Gilbert2026} would instead require about 70\% of the companions at 1.6--3.2~$M_\mathrm{Jup}$ and nearly all of those at 3.2--6.5~$M_\mathrm{Jup}$ to be impostors, and at 6.5--13~$M_\mathrm{Jup}$ our mean already matches that of the stars, so no level of contamination could raise it further.

Second, two planets on nearly circular orbits near a 2:1 period ratio produce the same astrometric signal, to first order in eccentricity, as a single planet on an eccentric orbit. 
This is the astrometric counterpart of the resoeccentric degeneracy known from RV surveys \citep{Anglada2010, Yahalomi2025, Greenfield2026}.
A coplanar pair mimics an eccentricity of about 1.3 times the mass ratio of the inner to the outer planet, so an apparent eccentricity of 0.45 would require an inner planet about a third as massive as the outer one. Both effects would raise the apparent eccentricities of giant planets, so they would weaken rather than create the decline at low masses, but they could contribute to the apparent convergence of massive planets with brown dwarfs.

Follow-up high-resolution spectroscopy can test both effects. A stellar impostor reveals itself through a second set of spectral lines or through RV variations far larger than a dark companion of the inferred mass would produce, and combining RVs with the Gaia epoch astrometry is a promising way to separate a single eccentric planet from a resonant pair \citep{Yahalomi2025}, although Bayesian model selection on the astrometry alone can often reveal the second planet \citep{Greenfield2026}.  
The 43 lowest-mass companions at S/N $\geq 13$ orbit relatively bright hosts (median $G = 11.0$) and have predicted RV semi-amplitudes of $K \approx 50$--80~m~s$^{-1}$, and the 143 companions between 9 and 20~$M_\mathrm{Jup}$ at the same S/N have $K \approx 190$--350~m~s$^{-1}$, so modest RV campaigns can confirm their orbits and measure their eccentricities independently of Gaia.

\section{Summary}\label{sec:summary}

We have refit the Gaia DR4 epoch astrometry of 1904 companions around G9--M1.5 dwarfs. Our adopted sample consists of 1781 companions between 0.8 and 120~$M_\mathrm{Jup}$ with S/N $\geq 4$, whose eccentricity distributions we inferred with a hierarchical model that includes an emulated DR4 selection function. Our main results are summarized below.

\begin{enumerate}
\item Our orbit fits recover the eccentricities of injected companions and of known RV companions down to S/N = 13. At S/N $< 13$ the real sample is about 0.1 too low in eccentricity, so we calibrate this deficit empirically and analyze a sample of 1781 companions with S/N $\geq 4$.
\item The mean eccentricity rises from about 0.3 at 1~$M_\mathrm{Jup}$ to 0.55 at 20~$M_\mathrm{Jup}$. The peak is more pronounced in mass ratio, reaching 0.59 near $q \approx 0.02$. Planets above about 4~$M_\mathrm{Jup}$ are already as eccentric as brown dwarfs.
\item Brown dwarfs and low-mass stars have the same mean eccentricity and nearly the same spread, $\mu_e = 0.47$ and $\sigma_e = 0.20$, which does not depend on companion mass, host metallicity, host mass, or orbital period and does not change at the hydrogen-burning limit.
\item Companions with masses between 9--20~$M_\mathrm{Jup}$, which span the deuterium-burning limit, appear more eccentric ($\mu_e = 0.52$) than those on either side ($\mu_e = 0.45$). Most lie below 13~$M_\mathrm{Jup}$, but in mass ratio the excess is strongest at $q \approx 0.02$, near the onset of the brown dwarf desert. Its local significance is 3.0$\sigma$ in companion mass and 4.5$\sigma$ in mass ratio.
\item Compared with warm Jupiters at 0.1--1~au and imaged planets at tens of au, Gaia cold Jupiters at 1--4~au are the most eccentric giant planets at every mass.  Moreover, in all three regimes the most massive planets are the most eccentric. Brown dwarfs show no evidence of eccentricity changes with separation. 
\item Together these results suggest that the eccentricities of giant planets reflect nurture, growing with the planet-to-star mass ratio as dynamical excitation becomes more effective, whereas those of brown dwarfs and stars reflect nature. If the excess is real, the planetary sequence keeps rising until the planet population ends near $q \approx 0.025$, or about 20~$M_\mathrm{Jup}$, and brown dwarfs and stars form a separate, flat sequence above it.
\end{enumerate}

Giant planets below about 4~$M_\mathrm{Jup}$ are less eccentric than more massive companions, as RV surveys also find, whereas companions between 4 and 20~$M_\mathrm{Jup}$ around K and early M dwarfs are at least as eccentric as the brown dwarfs and low-mass stars above 20~$M_\mathrm{Jup}$. RV follow-up of the lowest-mass Gaia companions and of those near the deuterium-burning limit, together with the doubled baseline of the final Gaia data release, will test both the decline at low masses and the excess near 13~$M_\mathrm{Jup}$.

\begin{acknowledgments}
We thank William Thompson for helpful conversations about Gaia astrometry.
J.W.X. and S.W.Y. are thankful for support from the Heising-Simons Foundation 51 Pegasi b Fellowship (grants \#2025-5887 and  \#2023-4301). 
K.F. acknowledges support through the NASA Hubble Fellowship grant HST-HF2-51574.001-A, awarded by the Space Telescope Science Institute, which is operated by the Association of Universities for Research in Astronomy, Inc., for NASA under contract NAS5-26555.
This work has made use of data from the European Space Agency (ESA) mission {\it Gaia} (\url{https://www.cosmos.esa.int/gaia}), processed by the {\it Gaia} Data Processing and Analysis Consortium (DPAC, \url{https://www.cosmos.esa.int/web/gaia/dpac/consortium}). Funding for the DPAC has been provided by national institutions, in particular the institutions participating in the {\it Gaia} Multilateral Agreement. This research has made use of the NASA Exoplanet Archive, which is operated by the California Institute of Technology under contract with the National Aeronautics and Space Administration under the Exoplanet Exploration Program. 
We used Claude (Anthropic) to assist with coding and writing. The authors take full responsibility for the content of this paper.
\end{acknowledgments}

\facilities{Gaia}

\software{\texttt{emcee} \citep{ForemanMackey2013}, NumPy, SciPy, Matplotlib, pandas, PyArrow}

\newpage

\appendix
\setcounter{table}{0}
\renewcommand{\thetable}{A\arabic{table}}
\renewcommand{\theHtable}{A\arabic{table}}

\section{Mean Eccentricity in Broad Mass Bins and by S/N}\label{sec:broadbins}

Table~\ref{tab:results} lists the mean eccentricity in broader bins of companion mass, which match those of \citet{Gilbert2026} below 13~$M_\mathrm{Jup}$, for the adopted sample, for companions at S/N $\geq 13$ with and without the selection term, and for companions at S/N $< 13$ without the empirical correction.

Figure~\ref{fig:snr} shows how the mean eccentricity depends on S/N in four ranges of companion mass. Above S/N of 13 the mean in each range does not change with S/N, and companions above 4~$M_\mathrm{Jup}$ lie near 0.47. Below S/N of 13 the uncorrected means fall, to about 0.35 at S/N of 9--13 in both the 4--13 and 13--80~$M_\mathrm{Jup}$ ranges, and the low-S/N correction restores them to their values at higher S/N. The lowest-mass companions are too noisy at low S/N to test the correction: their two bins below S/N of 13, at 0.49 and 0.25, scatter to either side of their mean of 0.35 at higher S/N.

\begin{deluxetable*}{lccccccccc}[h!]
\tabletypesize{\footnotesize}
\tablewidth{0pt}
\tablecaption{Mean Eccentricity in Broad Mass Bins and by S/N\label{tab:results}}
\tablehead{
\colhead{} & \multicolumn{2}{c}{Adopted sample} & \colhead{} & \multicolumn{3}{c}{S/N $\geq 13$} & \colhead{} & \multicolumn{2}{c}{S/N $< 13$, uncorrected} \\
\cline{2-3} \cline{5-7} \cline{9-10}
\colhead{Mass ($M_\mathrm{Jup}$)} & \colhead{$N$} & \colhead{$\mu_e$} & \colhead{} & \colhead{$N$} & \colhead{$\mu_e$} & \colhead{$\mu_e$ (no sel.)} & \colhead{} & \colhead{$N$} & \colhead{$\mu_e$}
}
\startdata
0.8--1.6 & 8 & 0.26 (0.17--0.39) & & 3 & 0.29 (0.15--0.47) & 0.47 & & 5 & 0.26 (0.15--0.42) \\
1.6--3.2 & 66 & 0.39 (0.35--0.45) & & 18 & 0.41 (0.34--0.48) & 0.42 & & 54 & 0.33 (0.28--0.37) \\
3.2--6.5 & 265 & 0.46 (0.43--0.49) & & 107 & 0.45 (0.42--0.48) & 0.47 & & 164 & 0.39 (0.35--0.45) \\
6.5--13 & 275 & 0.48 (0.46--0.49) & & 218 & 0.48 (0.47--0.50) & 0.49 & & 70 & 0.36 (0.30--0.42) \\
13--23.1 & 72 & 0.49 (0.47--0.52) & & 66 & 0.50 (0.48--0.52) & 0.50 & & 33 & 0.21 (0.14--0.28)\tablenotemark{a} \\
23.1--40 & 80 & 0.46 (0.44--0.48) & & 77 & 0.46 (0.44--0.48) & 0.46 & & 27 & 0.23 (0.16--0.32)\tablenotemark{a} \\
40--80 & 440 & 0.472 (0.463--0.481) & & 432 & 0.473 (0.464--0.482) & 0.471 & & 11 & 0.31 (0.27--0.36)\tablenotemark{a} \\
80--120 & 575 & 0.465 (0.456--0.473) & & 570 & 0.464 (0.455--0.473) & 0.463 & & 7 & 0.43 (0.39--0.47)\tablenotemark{a} \\
\cline{1-10}
0.8--4 & 138 & 0.38 (0.34--0.42) & & 43 & 0.35 (0.30--0.39) & 0.40 & & 103 & 0.36 (0.31--0.43) \\
4--20 & 529 & 0.48 (0.47--0.50) & & 352 & 0.49 (0.48--0.50) & 0.50 & & 213 & 0.35 (0.32--0.39) \\
4--120 & 1643 & 0.470 (0.465--0.475) & & 1448 & 0.470 (0.465--0.476) & 0.471 & & 268 & 0.33 (0.31--0.35) \\
20--120 & 1114 & 0.467 (0.461--0.472) & & 1096 & 0.467 (0.461--0.472) & 0.465 & & 55 & 0.32 (0.29--0.35) \\
\enddata
\tablecomments{$\mu_e$ is the median and 68\% credible interval of the mean of the Beta population model. The adopted sample contains the companions with S/N $\geq 4$; those with S/N of 4--13 include the empirical correction of Section~\ref{sec:snrcal}. The S/N $\geq 13$ columns use no low-S/N correction, and the column labeled ``no sel.'' gives the median without any selection term. The last two columns apply the selection term of Section~\ref{sec:popmodel} alone to companions with S/N $< 13$, including those below 4. Below 13~$M_\mathrm{Jup}$ the bins match those of \citet{Gilbert2026}; the narrower bins of Figure~\ref{fig:mass} are listed in Table~\ref{tab:narrow}. The last four rows show results for larger groups in companion mass. Values are given to two decimal places, or to three where the 68\% interval is narrower than 0.02.}
\tablenotetext{a}{Mostly orbits with periods near 1~yr, where $\sigma_\varpi$ is inflated and S/N underestimates the orbit's detectability.}
\end{deluxetable*}

\setcounter{figure}{0}
\renewcommand{\thefigure}{A\arabic{figure}}
\renewcommand{\theHfigure}{A\arabic{figure}}

\begin{figure}[t]
\centering
\includegraphics[width=\columnwidth]{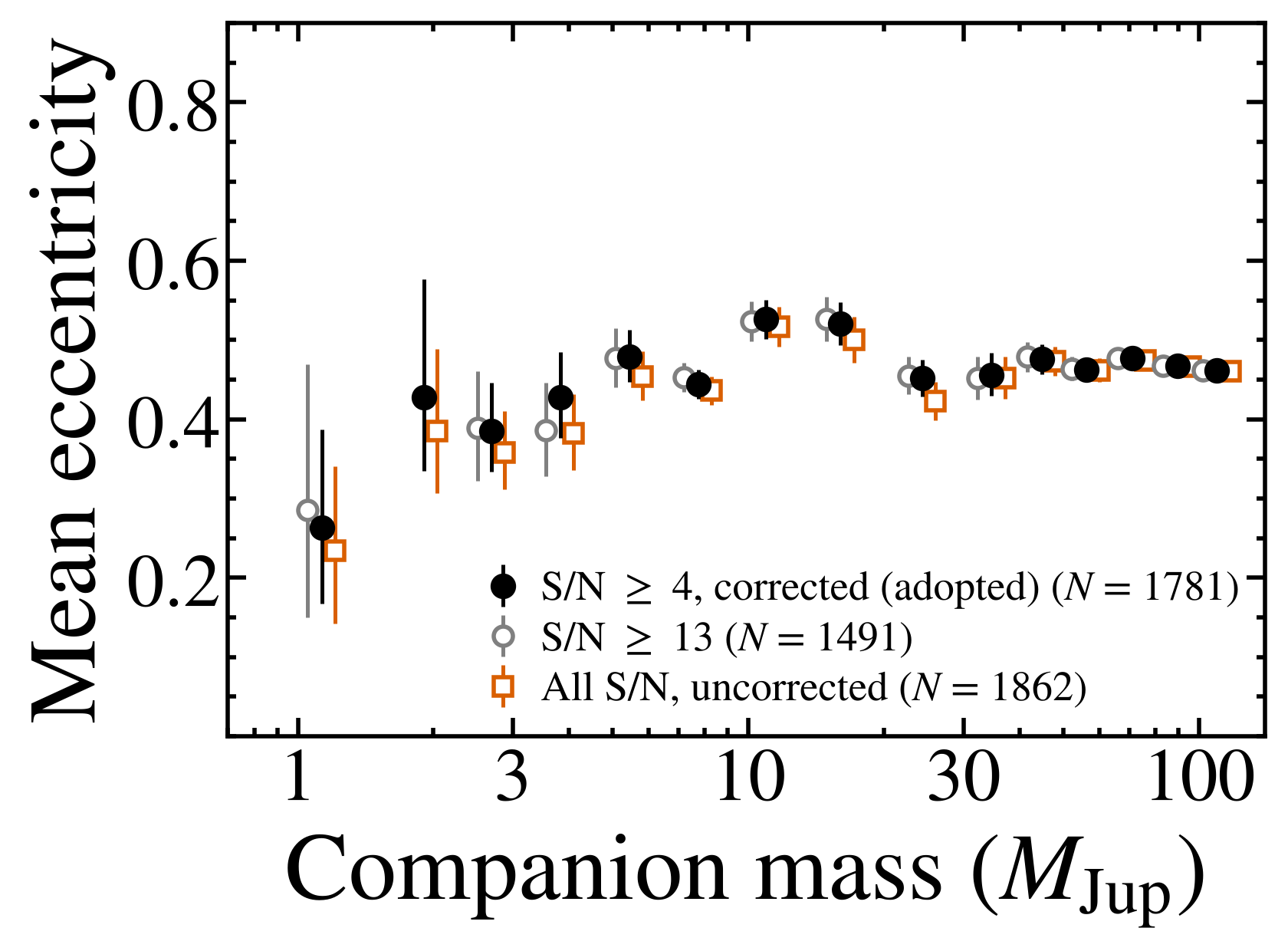}
\caption{Selection-corrected mean eccentricity versus companion mass for three treatments of low-S/N companions: the adopted sample with the empirical correction (black circles), companions with S/N $\geq 13$ alone (gray open circles), and all companions regardless of S/N without the correction (orange open squares). Points show the narrow mass bins of Figure~\ref{fig:mass} and Table~\ref{tab:narrow}, offset slightly in mass for clarity, with 68\% credible intervals; bins with fewer than three companions are omitted, and the legend gives the total number of companions in each treatment. The adopted values agree with those at S/N $\geq 13$, whereas including low-S/N companions without the correction lowers the means most in the planet bins, where these companions are most numerous.}
\label{fig:allsnr}
\end{figure}

\begin{figure}[t]
\centering
\includegraphics[width=\columnwidth]{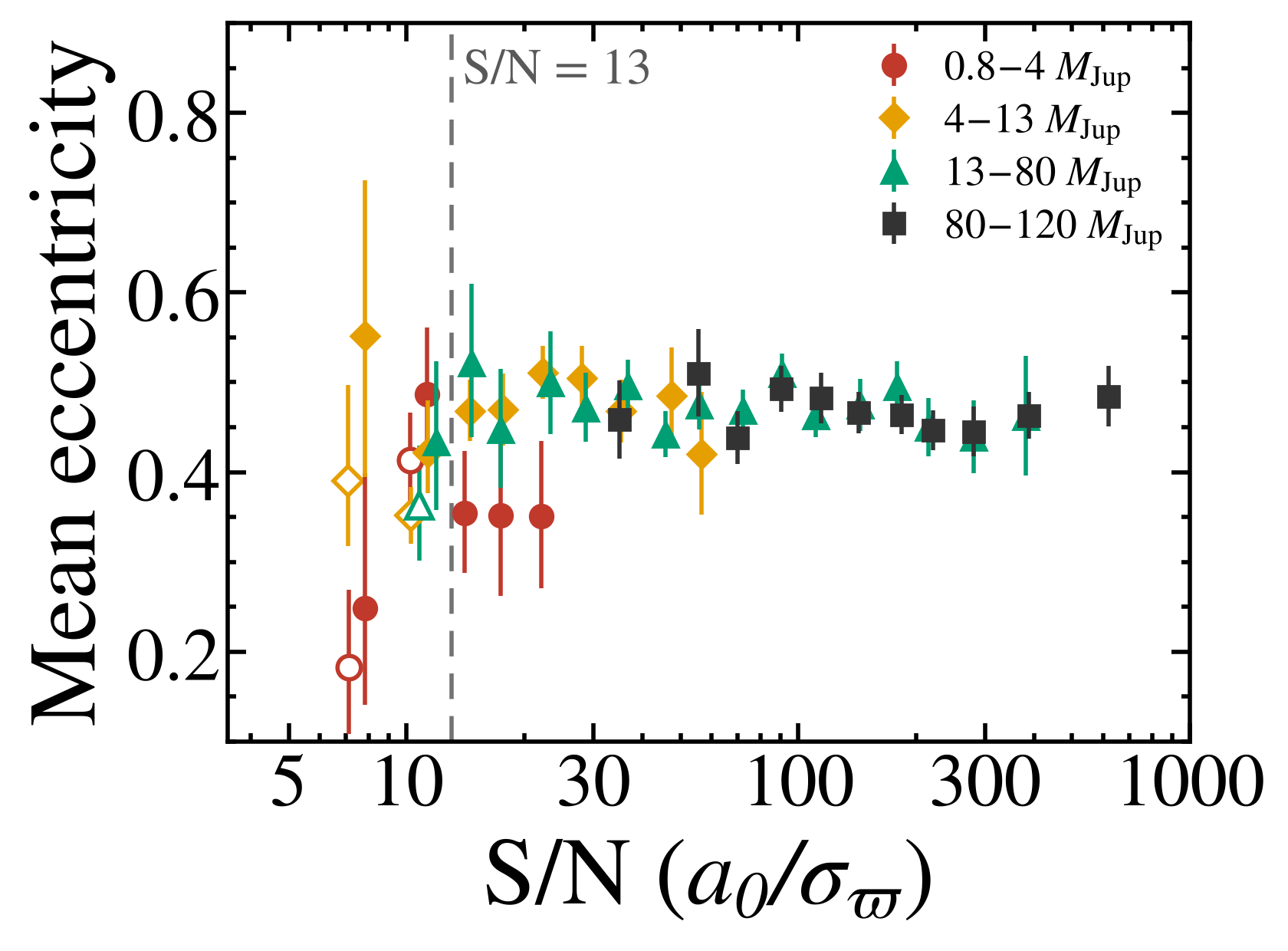}
\caption{Mean eccentricity versus S/N in four ranges of companion mass. Each point is the selection-corrected mean, with its 68\% interval, for the companions in one S/N bin, placed at their median S/N; bins with fewer than eight companions are omitted. Left of the dashed line at S/N $= 13$, each open symbol shows the mean without the low-S/N correction of Section~\ref{sec:snrcal}, and the filled symbol of the same color just to its right shows the corrected mean for the same companions.  Above S/N of 13 the mean does not change with S/N in any mass range, and companions between 0.8 and 4~$M_\mathrm{Jup}$ are less eccentric than more massive ones at the same S/N.}
\label{fig:snr}
\end{figure}

\section{Models of the Mean Eccentricity}\label{sec:breakmodels}
\setcounter{figure}{0}
\renewcommand{\thefigure}{B\arabic{figure}}
\renewcommand{\theHfigure}{B\arabic{figure}}
\setcounter{table}{0}
\renewcommand{\thetable}{B\arabic{table}}
\renewcommand{\theHtable}{B\arabic{table}}

We first fit all 1781 companions with a plateau model, in which the mean eccentricity is constant above a free break mass $m_b$ and declines linearly in $\log m$ below it, $\mu_e(m) = \mu_{e,0} - s\,\log_{10}(m_b/m)$ for $m < m_b$. The likelihood is the same selection-corrected form used for the binned fits, with one $\kappa_e$ shared by all companions and marginalized over the grid. We sample $\mu_{e,0}$, $\log_{10} m_b$ (uniform over 1--32~$M_\mathrm{Jup}$), $s \geq 0$, and $\gamma$, using \texttt{emcee} \citep{ForemanMackey2013}; the chains converge with $\hat{R} < 1.001$ for every parameter. The fit gives $\mu_{e,0} = 0.470 \pm 0.006$, $m_b = 5.5^{+3.8}_{-2.7}$~$M_\mathrm{Jup}$, and $s = 0.26^{+0.23}_{-0.13}$ per dex, which corresponds to a mean eccentricity of 0.37 (0.32--0.43) at 2~$M_\mathrm{Jup}$. This model improves the maximum log likelihood by 4.3 over a constant mean for two additional parameters, roughly a 2$\sigma$ preference, and the BIC, computed from binned means as described below, is 0.6 lower than for a constant mean. The same fit at S/N $\geq 13$ alone gives $m_b = 5.7^{+3.2}_{-2.8}$~$M_\mathrm{Jup}$, $s = 0.29^{+0.19}_{-0.15}$ per dex, and an improvement of 3.4, and in the joint fit the gold companions refine $\gamma$ to $2.5 \pm 0.6$, consistent with the calibration. Fitted in $\log q$, the plateau model places the break at $q_b = 7.8^{+3.5}_{-3.4} \times 10^{-3}$ with the same plateau and improves on a constant mean by 4.8, so with a free break, mass ratio describes the decline at low masses about as well as companion mass does. With host masses of 0.66--0.91~$M_\odot$ for the central 68\% of the sample, a given mass ratio spans a range of companion masses of about 40\%, enough to blur sharp features in one variable when the sample is binned in the other.

Because the plateau model holds the mean constant above the break, it cannot follow a mean that rises up to the excess near the deuterium-burning limit (Section~\ref{sec:bump}) and falls beyond it. We therefore compare a constant mean with two further shapes. The first is a connected broken line, linear in $\log m$ or $\log q$ on each side of the break, with independent slopes and a common value at the break. The second consists of two separate lines, one below the break and one above it, so that the mean can jump at the break. We fit each shape twice: first with the break fixed at the upper edge of the excess, at 20~$M_\mathrm{Jup}$ in companion mass and at $q = 0.025$ in mass ratio, where the brown dwarf desert begins and host metallicity drops (Section~\ref{sec:planetend}), and then with the break free, uniform in its logarithm over 4--60~$M_\mathrm{Jup}$ or $q = 0.006$--0.08. All of these fits use the likelihood of the binned fits with one $\kappa_e$ shared by all 1781 companions, and they marginalize over $\gamma$ using its posterior from the calibration sample (Section~\ref{sec:snrcal}); the slopes have uniform priors between $-1$ and 1 per dex. The chains converge with $\hat{R} < 1.002$ for every parameter. 

\begin{figure*}[p]
\centering
\includegraphics[width=0.72\textwidth]{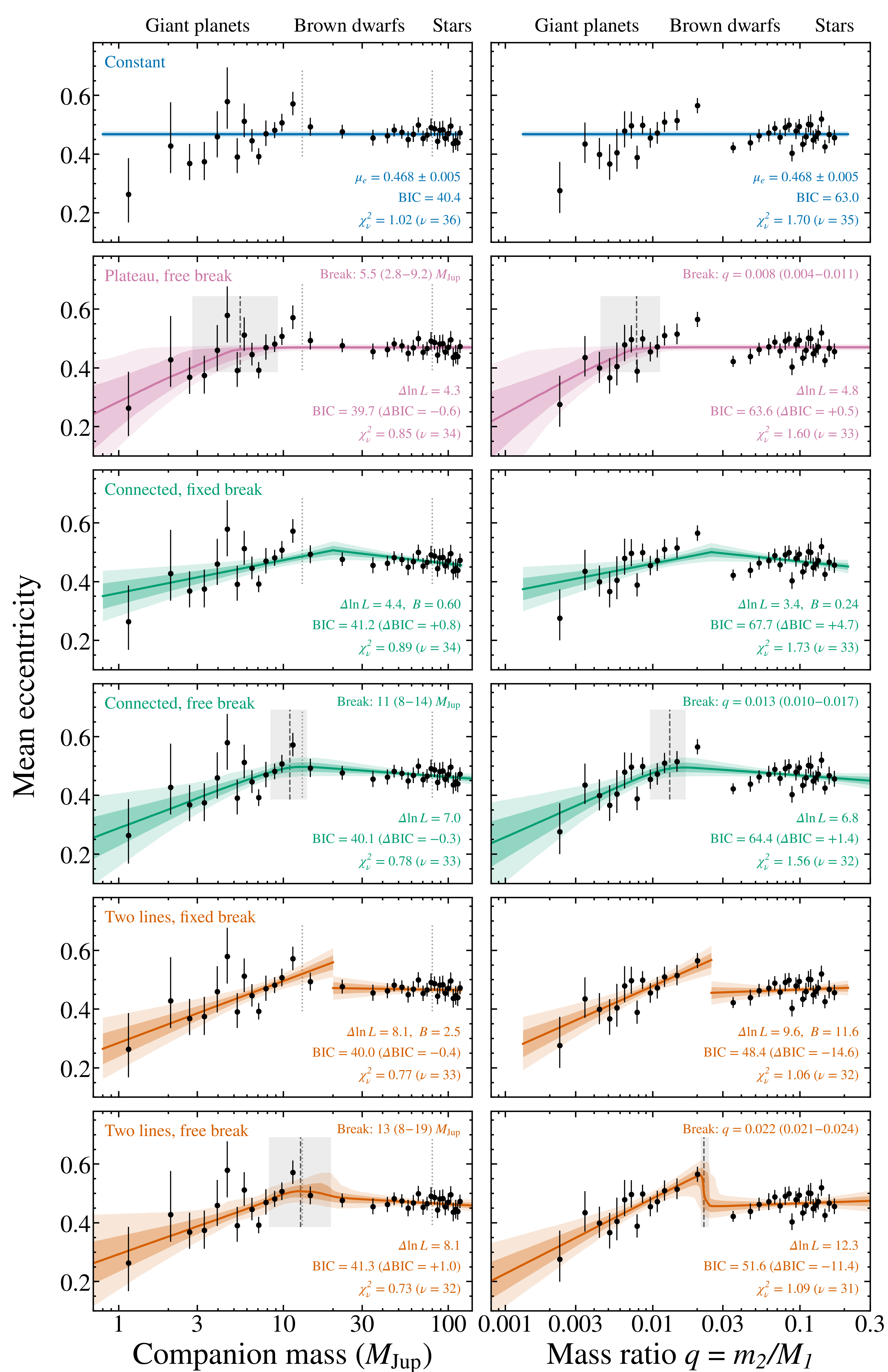}
\caption{Models of the mean eccentricity versus companion mass (left) and mass ratio $q = m_2/M_1$ (right), fitted to the binned means (points). Curves and bands show the posterior median and 68\% and 95\% ranges; gray bands and dashed lines show the 68\% range and median of a free break. Each panel lists the comparisons of Table~\ref{tab:breakmodels}, with the BIC and $\chi^2_\nu$ of the fit to the binned means. Dotted lines mark 13 and 80~$M_\mathrm{Jup}$.}
\label{fig:breakmodels}
\end{figure*}

We compare the models in three ways (Figure~\ref{fig:breakmodels}). The Bayes factor $B$ relative to the constant mean uses normalized uniform priors on the intercepts (0.05--0.85) and slopes ($-1$ to 1 per dex). We compute it only for the fixed breaks, because with a free break the posterior of the two-line model in companion mass has two separate peaks, which makes the evidence difficult to estimate reliably. The BIC comes from a direct fit of each model to binned means, with 50 companions per bin above 3~$M_\mathrm{Jup}$ or $q = 0.004$, as $\mathrm{BIC} = \chi^2_\mathrm{min} + k \ln N_\mathrm{bin}$, where $k$ is the number of parameters of the mean, including the break when it is free, and $N_\mathrm{bin}$ is 37 in companion mass and 36 in mass ratio. Finally, the gain in maximum log likelihood measures the improvement in the full, unbinned fit. Table~\ref{tab:breakmodels} lists the parameters and comparisons for every model.

\begin{deluxetable*}{lccccccccc}
\tabletypesize{\footnotesize}
\setlength{\tabcolsep}{4pt}
\tablewidth{0pt}
\tablecolumns{10}
\tablecaption{Models of the Mean Eccentricity\label{tab:breakmodels}}
\tablehead{
\colhead{Model} & \colhead{Break} & \colhead{$\mu_b$} & \colhead{$\Delta\mu_b$} & \colhead{$s_-$} & \colhead{$s_+$} & \colhead{$\gamma$} & \colhead{$\Delta\ln L$} & \colhead{$B$} & \colhead{$\Delta$BIC}
}
\startdata
\cutinhead{Companion mass ($M_\mathrm{Jup}$)}
Constant & \nodata & $0.468 \pm 0.005$ & \nodata & \nodata & \nodata & $2.9 \pm 0.5$ & \nodata & \nodata & \nodata \\
Plateau, free break & $5.5^{+3.8}_{-2.7}$ & $0.470 \pm 0.006$ & \nodata & $0.26^{+0.23}_{-0.13}$ & \nodata & $2.5 \pm 0.6$ & 4.3 & \nodata & $-0.6$ \\
Connected, fixed break & 20 & $0.51 \pm 0.02$ & \nodata & $0.11 \pm 0.04$ & $-0.07 \pm 0.03$ & $2.5 \pm 0.6$ & 4.4 & 0.60 & $+0.8$ \\
Connected, free break & $11 \pm 3$ & $0.50 \pm 0.02$ & \nodata & $0.21 \pm 0.07$ & $-0.04 \pm 0.02$ & $2.4 \pm 0.6$ & 7.0 & \nodata & $-0.3$ \\
Two lines, fixed break & 20 & $0.56 \pm 0.02$ & $-0.09 \pm 0.03$ & $0.21 \pm 0.05$ & $-0.01 \pm 0.03$ & $2.4 \pm 0.6$ & 8.1 & 2.5 & $-0.4$ \\
Two lines, free break & $13^{+7}_{-5}$ & $0.52^{+0.04}_{-0.06}$ & $-0.02 \pm 0.06$ & $0.20 \pm 0.08$ & $-0.03 \pm 0.03$ & $2.4 \pm 0.6$ & 8.1 & \nodata & $+1.0$ \\
Two lines, conservative & 20 & $0.58 \pm 0.03$ & $-0.11 \pm 0.04$ & $0.26 \pm 0.07$ & $0.00 \pm 0.04$ & \nodata & 6.1 & 0.72 & \nodata \\
\cutinhead{Mass ratio}
Constant & \nodata & $0.468 \pm 0.005$ & \nodata & \nodata & \nodata & $2.9 \pm 0.5$ & \nodata & \nodata & \nodata \\
Plateau, free break & $0.0078 \pm 0.0034$ & $0.470 \pm 0.006$ & \nodata & $0.26^{+0.22}_{-0.12}$ & \nodata & $2.5 \pm 0.6$ & 4.8 & \nodata & $+0.5$ \\
Connected, fixed break & 0.025 & $0.50 \pm 0.02$ & \nodata & $0.10 \pm 0.04$ & $-0.05 \pm 0.03$ & $2.5 \pm 0.6$ & 3.4 & 0.24 & $+4.7$ \\
Connected, free break & $0.013 \pm 0.004$ & $0.50 \pm 0.02$ & \nodata & $0.22 \pm 0.08$ & $-0.04 \pm 0.02$ & $2.4 \pm 0.6$ & 6.8 & \nodata & $+1.4$ \\
Two lines, fixed break & 0.025 & $0.57 \pm 0.02$ & $-0.11 \pm 0.03$ & $0.22 \pm 0.05$ & $0.02 \pm 0.03$ & $2.4 \pm 0.6$ & 9.6 & 12 & $-14.6$ \\
Two lines, free break & $0.022^{+0.002}_{-0.001}$ & $0.57 \pm 0.03$ & $-0.12 \pm 0.04$ & $0.26 \pm 0.06$ & $0.02 \pm 0.03$ & $2.3 \pm 0.6$ & 12.3 & \nodata & $-11.4$ \\
Two lines, conservative & 0.025 & $0.60 \pm 0.03$ & $-0.15 \pm 0.04$ & $0.29 \pm 0.07$ & $0.03 \pm 0.04$ & \nodata & 8.5 & 23 & \nodata \\
\enddata
\tablecomments{Posterior medians and 68\% intervals. $\mu_b$ is the mean eccentricity just below the break, $\Delta\mu_b$ the jump at the break, and $s_-$ and $s_+$ the slopes below and above it (per dex). Relative to a constant mean, $\Delta\ln L$ is the gain in maximum log likelihood, $B$ the Bayes factor (fixed breaks only), and $\Delta$BIC the change in BIC from fits to the binned means.}
\end{deluxetable*}

The two-line model yields the highest likelihood in both variables. In mass ratio, it also has the lowest BIC. In companion mass, all models lie within one BIC unit of the constant model. With two lines, the mean rises by $0.21 \pm 0.05$ per dex to $0.56 \pm 0.02$ at 20~$M_\mathrm{Jup}$, and above the break it drops by $0.09 \pm 0.03$ to $0.47 \pm 0.02$, with no trend among the brown dwarfs and stars ($-0.01 \pm 0.03$ per dex). This improves the maximum log likelihood by 8.1 over a constant mean and by 3.7 over a connected line with the same break. The Bayes factor favors two lines over a constant mean by 2.5 and over a connected line by 4.2, weak evidence on the empirical scale of \citet{Trotta2008}, and the BIC is nearly the same as for a constant mean ($\Delta\mathrm{BIC} = -0.4$, compared to $+0.8$ for the connected line). Had we fixed the break at the deuterium-burning limit instead, a connected line would have been preferred ($B = 6.6$, compared to 1.2 for two lines), so in companion mass the preferred shape depends on where the break is placed. In mass ratio the preference is clearer. Two separate lines improve on a constant mean by 9.6 and on a connected line by 6.2, and they reduce $\chi^2_\nu$ for the binned means from 1.70 to 1.06. They are favored over a connected line by a Bayes factor of about 50, moderate evidence on the same scale, and have the lowest BIC of any model ($\Delta\mathrm{BIC} = -14.6$), whereas the connected line is disfavored relative to a constant mean ($B = 0.24$; $\Delta\mathrm{BIC} = +4.7$). Below the break, the mean rises by $0.22 \pm 0.05$ per dex and reaches $0.57 \pm 0.02$ at $q = 0.025$, about 20~$M_\mathrm{Jup}$ for the median host of 0.77~$M_\odot$. Above it, the mean drops by $0.11 \pm 0.03$ to $0.46 \pm 0.02$, and the brown dwarfs and stars show no trend with mass ratio ($0.02 \pm 0.03$ per dex).

Leaving the break free gives the same picture (Figure~\ref{fig:breakmodels}). With two separate lines, the break in mass ratio lands at $q_b = 0.022$ (0.021--0.024), just below the value we fixed. In companion mass, the posterior of the break has two peaks, near 13 and near 20~$M_\mathrm{Jup}$ (68\% range 8--19~$M_\mathrm{Jup}$), and the likelihood is marginally highest near 20~$M_\mathrm{Jup}$. For two lines, freeing the break improves the maximum log likelihood by at most 2.6, less than its cost in the BIC. A connected line with a free break instead turns over at the peak of the excess, at 11 (8--14)~$M_\mathrm{Jup}$ or $q = 0.013$ (0.010--0.017), and still fits less well than two lines.

These comparisons point to structure at the break. Compared to a constant mean, the Bayesian evidence favors two lines in both variables, by factors of 2.5 in companion mass and 12 in mass ratio, and in mass ratio a constant mean does not describe the binned means acceptably ($\chi^2_\nu = 1.70$, compared with 1.02 in companion mass). We therefore adopt two separate lines in both mass and mass ratio (Figure~\ref{fig:mass}; Section~\ref{sec:massresults}). Together, these comparisons support a mean eccentricity that rises with companion mass until about 20~$M_\mathrm{Jup}$ and with mass ratio until $q \approx 0.025$, and then drops to a flat level shared by the brown dwarfs and stars above it, which the mass ratio resolves more sharply because it removes the spread in host mass.

\bibliography{gaia_dr4_ecc}{}
\bibliographystyle{aasjournalv7}

\end{document}